\documentclass[11pt,a4paper]{article}

\usepackage[T1]{fontenc}
\let\savedboldmath\boldmath
\usepackage{amsmath,amssymb,amsthm,mathptmx,microtype}
\usepackage[margin=1in]{geometry}
\let\boldmath\savedboldmath
\SetSymbolFont{operators}{bold}{OT1}{ptm}{bx}{n}
\SetSymbolFont{letters}{bold}{OML}{txmi}{bx}{it}
\SetSymbolFont{symbols}{bold}{OMS}{txsy}{bx}{n}
\usepackage{xcolor,enumitem,needspace}
\usepackage{tikz}
\usetikzlibrary{decorations.pathreplacing,arrows.meta}
\newcommand{\bip}{\operatorname{b}}
\definecolor{mark}{HTML}{A54010}
\definecolor{ink}{HTML}{164866}
\definecolor{paper}{HTML}{E4EFF5}
\usepackage[hidelinks,bookmarksnumbered=true]{hyperref}
\hypersetup{pdfauthor={Amir Belgi and Zeev Nutov},
 pdftitle={Preserving Node Connectivity. Edge Sampling, Orientations and a Question of Lovász},pdfkeywords={node connectivity, sampling, orientations, bipartite spanning subgraphs, budgeted network design}}
\newtheorem{theorem}{Theorem}
\newtheorem{separation}{Theorem}

\newtheorem{proposition}[theorem]{Proposition}
\newtheorem{corollary}[theorem]{Corollary}
\newtheorem{lemma}[theorem]{Lemma}
\newcommand{\bis}[1]{\mathbb{#1}}
\allowdisplaybreaks[1]
\newcommand{\arx}[1]{\href{https://arxiv.org/abs/#1}{\mbox{arXiv:#1}}}
\newcommand{\floor}[1]{\lfloor #1\rfloor}
\newcommand{\ceil}[1]{\lceil #1\rceil}

\newcommand{\para}[1]{\paragraph{#1.}}
\newcommand{\aidisclosure}{\paragraph{AI disclosure.}
We used large language models to develop proof strategies, test arguments, search for counterexamples, and revise the exposition. The authors are responsible for checking the mathematical arguments and take full responsibility for the results and their presentation.}
\title{Preserving Node Connectivity\\
Edge Sampling, Orientations and a Question of Lov\'asz}
\author{Amir Belgi\\
  \small Independent Researcher, Israel
  \and
  Zeev Nutov\\
  \small The Open University of Israel, Ra'anana, Israel}
\date{}
\begin{document}
\maketitle

\begin{abstract}
How much node connectivity survives when we retain each edge of an $n$-node graph $G$
independently with probability $p$? Karger's theorem answers the analogous question
for edge connectivity. If $G$ has edge connectivity $\lambda$ and $p\lambda\gg\log n$,
the sampled graph has edge connectivity $(1\pm o(1))p\lambda$ with high probability.
Censor-Hillel et al.\ proved that if $G$ is $K$-connected and $pK\ge C\log n$,
the sampled graph has node connectivity $\Omega(pK)$ with high probability.
This left the leading constant open. We prove the sharp lower bound
$(1-o(1))pK$ with high probability for $pK\gg\log n$.

At $p=1/2$ this gives at least $(1/2-o(1))K$ for $K\gg\log n$.
A random cut also keeps each edge with probability $1/2$, though the crossing events
need not be jointly independent. Answering Lov\'asz's 1989 question, we give for every
$k\ge3$ a $(2k-1)$-connected graph with no $k$-connected spanning bipartite subgraph.
We also give graphs with $\log n=\Theta(K)$ in which even the best spanning bipartite subgraph has connectivity at most
$(3/7+o(1))K$.

Thomassen and Jackson conjectured that every $2k$-connected graph has a
$k$-connected orientation. For fixed $\varepsilon>0$ and $k\ge C_\varepsilon\log n$,
a uniform random orientation of a $(2+\varepsilon)k$-connected graph is
$k$-connected with high probability. In this range connectivity
$(1+\varepsilon)rk+2t$ suffices to pack $r$ $k$-connected spanning subgraphs
and $t$ spanning trees, all pairwise edge-disjoint. The known sufficient bound
for arbitrary $n$ is $rk(k+1)+2t$.

Bipartite matchings give the sharp coefficient for independent sampling from the biset LP.
Under an edge cost budget we give a randomized $1.97$-approximation when the optimum
node connectivity is at least $C_0\log n$.
\end{abstract}
\section{Introduction}\label{opening}
Let $G=(V,E)$ be a simple undirected graph on $n\ge2$ nodes. Retain each
edge independently with probability $p$ to form $\boldsymbol{G_p}$.
If $G$ has edge connectivity $\lambda$ and $p\lambda\gg\log n$, then $G_p$ has
edge connectivity $(1\pm o(1))p\lambda$ with high probability~\cite{kar}.
What happens to node connectivity?

A graph is \textbf{\boldmath$K$-connected} if it has more than $K$ nodes and stays connected
after fewer than $K$ node deletions. Its \textbf{node connectivity} $\boldsymbol{\kappa(G)}$ is the largest such $K$
(or zero if none exists). We write $u\gg v$ for $u/v\to\infty$ and use natural logarithms.
\textbf{With high probability} means with probability at least $1-n^{-c}$ for some constant $c>0$ and all large $n$.

For $K$-connected $G$ and $pK\ge C\log n$, Censor-Hillel et al.~\cite{ch}
proved $\kappa(G_p)=\Omega(pK)$ with high probability.
Ghaffari~\cite[Section~5.5, pp.~102--103]{mg} asked about the leading constant
for edge sampling. Can we guarantee $(1-\eta)pK$ for fixed $\eta>0$
when $pK\ge C_\eta\log n$?

\begin{theorem}[Edge sampling]\label{ordinary}
There is an absolute constant $C$ such that if $G$ is $K$-connected,
$0<p\le1$, $0<\eta<1$ and $pK\ge C\eta^{-4}\log n$, then
\[
 \Pr[\kappa(G_p)<(1-\eta)pK]\le e^{-\eta^2 pK/32}.
\]
If $pK\gg\log n$, then $\kappa(G_p)\ge(1-o(1))pK$ with probability $1-n^{-\omega(1)}$.
\end{theorem}
Sampling $K_{K+1}$ gives expected degree $pK$, so the constant $1$ is sharp.
One set $X$ can separate the remaining sides for exponentially many minimum node-cuts.
We group the sets $X$ by their intersection with a small random node set and use
majority vote to predict the rest of $X$ (Section~\ref{sec:idea}).

\para{Orientations}
Thomassen and Jackson conjectured that every
$2k$-connected graph has a $k$-connected orientation~\cite[Conjecture~11]{tho}.
For arbitrary $n$, Garamv\"olgyi et al.~\cite{gjkv} proved a quadratic bound,
improved to $(8+o(1))k^2$ by Bai et al.~\cite[Abstract]{bby}.
For $k\ge C_\varepsilon\log n$ a uniform random orientation works with high
probability if $\kappa(G)\ge(2+\varepsilon)k$ (Corollary~\ref{orientation}).

\para{Packing and removable spanning trees}
Bai et al.~\cite[Abstract]{bby} proved that connectivity \mbox{$rk(k+1)+2t$}
suffices to pack $r$ $k$-connected spanning subgraphs and $t$ spanning trees,
all pairwise edge-disjoint. For $k\ge C_\varepsilon\log n$, connectivity
$(1+\varepsilon)rk+2t$ suffices and $rk+2t$ is necessary in general
(Corollary~\ref{pack}). For $t=0$, assigning edges independently and uniformly
to $r$ parts works with high probability.
Garamv\"olgyi et al.~\cite[Theorem~1.8]{gjkv} proved Kriesell's conjecture that for
each $k$ every sufficiently connected graph $G$ has a spanning tree $T$ with
$\kappa(G-E(T))\ge k$. If $K-2t\gg\log n$, we can delete the edges of $t$ edge-disjoint
spanning trees and retain connectivity at least $(1-o(1))(K-2t)$.

\para{A question of Lov\'asz}
In 1989 Lov\'asz~\cite[p.~434]{lovasz} asked whether every $(2k-1)$-connected graph
has a $k$-connected spanning bipartite subgraph. We give counterexamples for every
$k\ge3$ (Theorem~\ref{small}). Thus even the best cut can lose more than half the
connectivity. For large $k$ and $n\ge2^{k/3}$ even connectivity
$\tfrac73 k-O(\sqrt{k})$ need not suffice (Theorem~\ref{large}).

\subsection{Independent sampling and a random cut}
Every edge of a bipartite subgraph crosses the cut given by its two parts.
If we assign each node independently to one of two sides with equal probability,
each edge crosses with probability $1/2$. The crossing events need not be jointly
independent, so Theorem~\ref{ordinary} does not apply.

For example, independent edge sampling at rate $1/2$ in $K_{K,K}$ gives
connectivity at least $(1/2-o(1))K$ with high probability. The
graph of crossing edges is disconnected unless the cut is the original
bipartition. Indeed, every path of crossing edges between nodes in the
same original part has even length, so its ends lie on the same side of
the cut. Here a suitable cut retains all the connectivity. Lov\'asz asked whether some cut always
retains at least half, rounded up.

Theorem~\ref{large}(ii) gives graphs with $\log n=\Theta(K)$ on which every
cut retains at most $(3/7+o(1))K$. Whether one can always retain
$(1/2-o(1))K$ when $K\gg\log n$ remains open.
\subsection{One set for many node-cuts in the proof of Theorem~\ref{ordinary}}\label{sec:idea}
\noindent
\begin{minipage}[c]{.366\linewidth}\centering
\refstepcounter{figure}\label{fig:cliques}
\begin{tikzpicture}[x=1cm,y=.85cm,point/.style={circle,draw=ink,line width=.7pt,fill=white,minimum size=4.45mm,inner sep=0pt,font=\small},gone/.style={fill=mark!36,draw=mark,line width=1pt}]
\foreach \i/\a/\b in {0/0/0,1/.20/1,2/.20/2,3/0/3,4/-1.07/1.5}{
 \coordinate (l\i) at (\a,\b);
 \coordinate (r\i) at ({2.5-\a},\b);}
\foreach \i in {0,...,3}{\pgfmathtruncatemacro{\start}{\i+1}
 \foreach \j in {\start,...,4}{\draw[ink!52,line width=.62pt] (l\i)--(l\j);
 \draw[ink!52,line width=.62pt] (r\i)--(r\j);}
 \draw[ink,thick] (l\i)--(r\i);}
\foreach \i in {0,...,4}{\node[point] at (l\i){$1$};\node[point] at (r\i){$0$};}
\foreach \i in {0,3}{\node[point,gone] at (l\i){$1$};}
\foreach \i in {1,2}{\node[point,gone] at (r\i){$0$};}
\end{tikzpicture}
\par\smallskip{\small\textbf{Figure \thefigure.} For $K=4$ the same set $X$ (label $1$) works for all $16$ choices. Shading shows one deletion set.}
\end{minipage}\hfill
\begin{minipage}[c]{.619\linewidth}
Two cliques of order $K+1$ are joined by $K$ disjoint edges.
Fewer than $K$ node deletions leave an edge between the cliques.
Deleting one endpoint of each of these $K$ edges disconnects the graph.
There are $2^K$ such minimum \textbf{node-cuts}, that is, sets of nodes
whose deletion disconnects the graph.

\smallskip
\noindent In Figure~\ref{fig:cliques} the four joining edges form a matching.
Whichever endpoint we delete on each joining edge, the same set $X$ of five
nodes contains all remaining nodes on the left and none on the right.
\end{minipage}

\medskip
Karger's cut count~\cite{kar} bounds the number of minimum edge cuts by a polynomial.
Here the same $X$ works for all $2^K$ minimum node-cuts. We therefore
consider sets $X$ that separate the remaining sides. Even these can be
too numerous. We group them by $X\cap U$ for a small random node set $U$.
Lemma~\ref{fixedU} sums over these intersections using a random spanning tree of $G[U]$.

In the two-clique example, let $U$ contain at least two nodes of each clique.
Every node outside $U$ has at least two neighbors in $U$ in its own clique and at most one
in the other. Thus $X\cap U$ determines $X$ by majority. In general we want $U$ to avoid the deleted nodes and each remaining node outside
$U$ to have many neighbors in $U$. If the majority at such a node is wrong, at least half its edges to $U$
go to the opposite side. All those edges must be absent after sampling, which is unlikely.

For fixed $X$, we use internally disjoint paths to bound the probability
that $X$ separates two sides after a small number of node deletions.
We also bound this probability by the edges that must be absent for a
given choice of $X\cap U$ and a given set of majority errors.
Taking the geometric mean lets us sum over these choices without assuming
that the two estimates concern disjoint sets of edges.

\subsection{Organization and further results}
Sections~\ref{sec:ordinary}--\ref{three} give the sampling proof, its two
applications and the counterexample to Lov\'asz.
In the fractional version, $x$ satisfies the biset LP of
Section~\ref{fractional-sec} for requirement $K$. We retain each edge $e$
independently with probability $px_e$.
\par\medskip\noindent
\refstepcounter{table}\label{tab:results}%
{\small\textbf{Table \thetable.} Further results and where they are proved.}
\par\nopagebreak\smallskip\noindent
{\small\setlength{\tabcolsep}{3pt}\renewcommand{\arraystretch}{1.20}%
\begin{tabular*}{\linewidth}{@{}l@{\extracolsep{\fill}}ll@{}}
\hline
\textbf{Problem}&\textbf{Result}&\textbf{Section}\\ \hline
Sampling from a fractional solution & Sharp coefficient given by bipartite matchings & \ref{fractional-sec}--\ref{sharp}\\
Maximum connectivity within a budget & Deterministic factor $4$, randomized factor $1.97$ & \ref{sec:budget}\\
Connectivity sufficient for a bipartite & Lower bound $\tfrac73 k-O(\sqrt{k})$ for large $k$ & \ref{cycle}\\
$k$-connected spanning subgraph & and $n\ge 2^{k/3}$ & \\
Best spanning bipartite subgraph & Hardness within $2-\varepsilon$, constant factor & \ref{hard}--\ref{alg}\\
Bipartite subgraph within a budget & Hardness with a binding budget (Theorem~\ref{sep}) & \ref{joint}\\
\hline
\end{tabular*}}\par\smallskip
The fractional bound assumes $pK\gg\log n$. For the $1.97$-approximation
we require that the maximum connectivity within budget be at least
$C_0\log n$. The constant-factor algorithm for bipartite subgraphs
requires $\kappa(G)\ge C\log n$.
Section~\ref{limits} discusses the thresholds and open questions.
The appendices give smaller counterexamples and packings under several budgets.

\subsection{Bisets and node deletions}
A \textbf{biset} $\boldsymbol{\bis{A}}=(A,A^+)$ consists of an
\textbf{inner part} $A$ and an \textbf{outer part} $A^+$ with
$A\subseteq A^+\subseteq V$. Its \textbf{boundary} is
$\boldsymbol{\partial\bis{A}}=A^+\setminus A$ and its \textbf{co-set}
is $\boldsymbol{A^*}=V\setminus A^+$. The biset is \textbf{proper} if
$A,A^*\ne\varnothing$. An edge \textbf{covers} $\bis{A}$ if it joins
$A$ to $A^*$. The set of these edges is $\boldsymbol{\delta(\bis{A})}$.
A graph covers $\bis{A}$ if one of its edges does. We write
$\boldsymbol{\delta(X)}$ for the cut between $X$ and $V\setminus X$,
and $\boldsymbol{\delta(v)}$ for the edges incident to $v$.
A cut is \textbf{nontrivial} if both sides are nonempty.

Let $0<d\le n-1$. A spanning subgraph has connectivity less than $d$
exactly when it leaves some proper biset $\bis{A}$ with
$|\partial\bis{A}|<d$ uncovered. Indeed, after deleting the boundary
no edge joins $A$ to $A^*$. Conversely, if deleting a set $S$ of fewer than $d$ nodes
disconnects the subgraph, we may take $A$ to be any remaining component and $A^+=A\cup S$.

For a proper biset $\bis{A}$, any set $X$ with $A\subseteq X\subseteq A^+$
separates the remaining sides. Each boundary node may be placed on either side.
Every edge of $\delta(X)$ either covers $\bis{A}$ or meets its boundary.
Thus if a spanning subgraph leaves $\bis{A}$ uncovered, each of its edges
in $\delta(X)$ meets the boundary.

In Figure~\ref{fig:cliques} let $X$ be the whole left clique. The inner part $A$
consists of the three remaining nodes on the left. The outer part $A^+$
is $X$ together with the two deleted nodes on the right. The same $X$ works
for all sixteen choices of deleted endpoints, although $A$ and $A^+$ change.
\section{Proof of Theorem~\ref{ordinary}}\label{sec:ordinary}
Let $G$ be $K$-connected and let $0<d\le n-1$.
For fixed $X$ and $s\in X$, $t\notin X$, Lemma~\ref{oneX} uses disjoint
paths to bound the probability that $G_p$ leaves some biset with
$s\in A\subseteq X\subseteq A^+$, $t\in A^*$ and $|\partial\bis{A}|<d$
uncovered. There can be too many sets $X$ to sum this bound directly.

Independently of $G_p$, sample each node with probability $q$ to form $U$.
Consider the event that some proper biset with $|\partial\bis{A}|<d$ is uncovered
and $U$ misses its boundary but has enough edges across its cuts and to
the remaining nodes (Section~\ref{sec:good}). We estimate this event in two ways.

\smallskip\noindent\emph{Lower bound, with $G_p$ fixed.}
If $\kappa(G_p)<d$, choose one such uncovered biset using $G_p$ alone.
For $q,d$ as in Section~\ref{sec:choice}, $U$ misses its boundary with probability
at least $e^{-2qd}$. Conditional on this, the edge requirements hold with
probability at least $1/2$ by Lemma~\ref{good}.

\smallskip\noindent\emph{Upper bound, with $U$ fixed.}
Given $Y=A\cap U$, assign each node outside $U$ to the majority side
among its neighbors in $U$. Boundary nodes may stay where assigned.
Thus $Y$ and the set $W$ of errors at remaining nodes determine a suitable
$X$. They also determine edges that must be absent. Lemma~\ref{fixedU}
sums the geometric mean of the two probability bounds over $Y,W$.
Lemma~\ref{all} then bounds $\Pr[\kappa(G_p)<d]$.

\begin{lemma}[A fixed set $X$]\label{oneX}
Let $X\subset V$, $s\in X$ and $t\notin X$ be fixed.
The probability that $G_p$ leaves uncovered some biset $\bis{A}$ with
\begin{equation}\label{compatible}
 s\in A\subseteq X\subseteq A^+,\qquad t\in A^*,\qquad |\partial\bis{A}|<d
\end{equation}
is at most $\Pr[\operatorname{Bin}(K,p)<d]$.
\end{lemma}
\begin{proof}
By Menger's theorem $G$ has $K$ internally disjoint $st$-paths.
On each path we call the first edge leaving $X$ the \textbf{marked edge}.
We choose the paths before sampling.
The number of retained marked edges has distribution $\operatorname{Bin}(K,p)$.
\begin{center}
\refstepcounter{figure}\label{fig:path}
\begin{tikzpicture}[x=1cm,y=1cm,point/.style={circle,draw=ink,fill=white,
inner sep=0pt,minimum size=4.8mm,font=\small},line width=.6pt]
\draw[ink!60] (0,0)--(1.3,.75)--(2.75,.75)--(4.2,.75)--(5.5,0)
  (0,0)--(1.3,0)--(2.75,0)--(4.2,0)--(5.5,0)
  (0,0)--(1.3,-.75)--(2.75,-.75)--(4.2,-.75)--(5.5,0);
\draw[draw=mark,line width=1.6pt] (1.3,.75)--(2.75,.75) (2.75,0)--(4.2,0);
\draw[white,line width=2pt] (1.3,-.75)--(2.75,-.75);
\draw[draw=mark,line width=1.3pt,dashed] (1.3,-.75)--(2.75,-.75);
\node[point,label=left:$s$] at (0,0) {$1$};
\node[point,label=right:$t$] at (5.5,0) {$0$};
\foreach \y in {-.75,0,.75}{
\node[point] at (1.3,\y) {$1$};
\node[point] at (4.2,\y) {$0$};}
\node[point] at (2.75,-.75) {$0$};
\node[point,fill=paper,very thick] at (2.75,.75) {$0$};
\node[point,fill=paper,very thick] at (2.75,0) {$1$};
\node[anchor=west,align=left,text width=8.1cm,font=\small] at (6.24,0)
{\textbf{Figure \thefigure.} Thin lines show the original paths. Label $1$ means membership in $X$.
The dashed marked edge was discarded. The two solid marks meet distinct shaded
boundary nodes, one in $X$ and one outside.};
\end{tikzpicture}
\end{center}
Suppose that $G_p$ leaves a biset $\bis{A}$ satisfying~\eqref{compatible} uncovered.
Each retained marked edge must have an end in $\partial\bis{A}$, since otherwise
it would cover $\bis{A}$. This holds even if no other edge of its path is retained.
The paths share only $s$ and $t$, neither of which is in $\partial\bis{A}$.
Thus distinct retained marked edges meet distinct boundary nodes, so at most
$|\partial\bis{A}|<d$ marked edges are retained.
\end{proof}

\subsection{Sampling nodes outside a fixed boundary}\label{sec:good}
We introduce weights for use in the fractional case.
For independent edge probabilities $\boldsymbol z=(z_e:e\in E)$ we write
$\boldsymbol{G_z}$ for the sampled graph and
$\boldsymbol{z(F)}=\sum_{e\in F}z_e$ for the weight of an edge set $F$.
In Theorem~\ref{ordinary} each $z_e=p$.

Let $M_0=8\log n$. A node set $U$ is \textbf{good for a biset} $\bis{A}$
with weights $z$ if $U\cap\partial\bis{A}=\varnothing$ and
\begin{enumerate}[label=(\roman*)]
\item $|U|\ge2$ and every nontrivial cut of $G[U]$ has weight at least $M_0$,
\item for each $v\notin U\cup\partial\bis{A}$, the edges from $v$ to $U$ have weight at least $M_0$.
\end{enumerate}
Both conditions concern $G$ before sampling. We use (i) to pack spanning
trees in $G[U]$. If $G_z$ leaves $\bis{A}$ uncovered and the
majority by weight is wrong at $v\notin U\cup\partial\bis{A}$, then at least half
the weight from $v$ to $U$ goes to the opposite side. By (ii) these missing
edges have total weight at least $M_0/2$.

\Needspace{6\baselineskip}
We use the node sampling theorem of Censor-Hillel et al.~\cite{ch} in the
following form~\cite[Theorem~5.1.1]{mg}. For absolute constants $a,c>0$,
if $H$ is $J$-connected on $m$ nodes and $U$ includes each node independently
with probability $q$, then
\begin{equation}\label{node-sampling}
 q^2J\ge a\log m\quad\Longrightarrow\quad
 \Pr[\kappa(H[U])<c q^2J]\le e^{-c q^2J}.
\end{equation}
For $m\le n$ we may assume $q^2J\ge a\log n$ and use the same error bound.
\begin{lemma}[A fixed biset]\label{good}
In this lemma $n$ may be any upper bound on $|V|$. Fix a proper biset
$\bis{A}$ with $K'=K-|\partial\bis{A}|>0$. Include each node outside its
boundary in $U$ independently with probability $0<q\le1$. If every $z_e=p>0$
and $pq^2K'\ge C_1\log n$ for sufficiently large $C_1$, then $U$ is good
for $\bis{A}$ with weights $z$ with probability at least $1-n^{-3}$.
\end{lemma}
\begin{proof}
Deleting the boundary leaves a $K'$-connected graph on at most $n$ nodes.
By~\eqref{node-sampling}, except with probability $e^{-cq^2K'}$, its
subgraph induced by $U$ has node connectivity at least $cq^2K'$.
This gives (i), since edge connectivity is at least node connectivity
and $pcq^2K'\ge M_0$.

Each remaining node has at least $K'$ neighbors outside the boundary.
By Chernoff's bound, all have at least $qK'/2$ neighbors in $U$ except
with probability $ne^{-qK'/8}$. This gives (ii) since $pqK'/2\ge M_0$.
For large enough $C_1$ the two failure probabilities sum to at most $n^{-3}$.
\end{proof}

\subsection{From one set to all bisets}\label{sec:all}
Use the edge probabilities $z_e$ as weights. For $U\subseteq V$ let $\mathcal D_U$
be the event that $G_z$ leaves uncovered some proper biset $\bis{A}$ with
$|\partial\bis{A}|<d$ for which $U$ is good.
\begin{lemma}[A fixed set $U$]\label{fixedU}
Suppose for all $s\in X\subset V$ and $t\notin X$ the probability
that $G_z$ leaves uncovered some biset satisfying~\eqref{compatible} is at most $f$.
Then $\Pr[\mathcal D_U]\le 3n\sqrt f$.
\end{lemma}
\begin{proof}
Assume (i), since otherwise $\mathcal D_U$ is impossible.
For each such biset, $U$ misses its
boundary, so every $X$ with $A\subseteq X\subseteq A^+$ has the same
intersection $Y=A\cap U$ with $U$.

For each $Y\subseteq U$ we form $\boldsymbol{X_Y}$ by adding to $Y$ all nodes
outside $U$ whose total edge weight to $Y$ is at least their weight to
$U\setminus Y$. For a biset with $A\cap U=Y$ the nodes on the wrong side are
$\boldsymbol{W}=(A\setminus X_Y)\cup(A^*\cap X_Y)\subseteq V\setminus(U\cup\partial\bis{A})$.
Changing membership in $X_Y$ for exactly these nodes gives
$X=X_Y\triangle W$ with $A\subseteq X\subseteq A^+$. We leave the
boundary nodes where they are.
\begin{center}
\refstepcounter{figure}\label{fig:vote}
\begin{tikzpicture}[x=1cm,y=1cm,point/.style={circle,draw=ink,fill=white,inner sep=0pt,minimum size=4.7mm,font=\small}]
\draw[fill=paper!52,draw=ink!35,rounded corners=3pt] (-.45,.26) rectangle (5.15,1.10);
\node[anchor=east,text=ink] at (-.46,.68) {$U$};
\foreach \i in {0,...,5}{\draw[draw=mark,densely dashed,line width=.82pt] (.52*\i,.68)--(2.34,-.92);}
\foreach \i in {6,...,9}{\draw[draw=ink,line width=.7pt] (.52*\i,.68)--(2.34,-.92);}
\foreach \i in {0,...,5}{\node[point] at (.52*\i,.68) {$1$};}
\foreach \i in {6,...,9}{\node[point] at (.52*\i,.68) {$0$};}
\node[point,line width=1pt,label=right:{$v\in A^*$}] at (2.34,-.92) {$0$};
\node[anchor=west,align=left,text width=9cm,font=\small] at (5.57,.03)
{\textbf{Figure \thefigure.} Six of the ten neighbors of $v$ in $U$ belong to $Y$. With equal weights this puts $v$ in $X_Y$. If $v\in A^*$, then $v\in W$. All six dashed edges must be absent for the biset to be uncovered.};
\end{tikzpicture}
\end{center}
For a fixed pair $Y,W$ there are two bounds on the probability that such
a biset gives this pair. First, $Y,W$ determine $X$, and some $s\in A$ and
$t\in A^*$ satisfy~\eqref{compatible}. Summing the assumed bound over
all $s\in X,t\notin X$ gives at most $n^2 f$.

Second, all edges between $Y$ and $U\setminus Y$ must be absent.
We denote their total weight by $w_Y$. A node $v\in W\cap X_Y$ belongs to $A^*$,
so every edge from $v$ to $Y$ is absent. A node $v\in W\setminus X_Y$
belongs to $A$, so every edge from $v$ to $U\setminus Y$ is absent.
By (ii) and the choice of $X_Y$ these edges have weight at least $M_0/2$
per node. Thus $Y,W$ determine both a suitable $X$ and the edges that must be absent, without determining the boundary.
By independence and $1-z_e\le e^{-z_e}$, the second bound is $\exp(-w_Y-M_0|W|/2)$.

For fixed $Y,W$ the two bounds may depend on the same edges. Their minimum is at most
their geometric mean. Since $M_0=8\log n$, summing over $Y,W$ gives
\[
 \Pr[\mathcal D_U]\le n\sqrt f
 \left(\sum_{Y\subseteq U}e^{-w_Y/2}\right)
 \left(\sum_{W\subseteq V\setminus U} n^{-2|W|}\right).
\]
The second sum is $(1+n^{-2})^{n-|U|}$. To bound the first we use
a spanning tree of $G[U]$. On a tree, specifying the side of a root and
which edges cross determines $Y$.

Sum (i) over the $a\ge2$ parts of a partition of $U$. Each edge between
parts is counted twice, so these edges have weight at least $aM_0/2$.
Thus $2z/M_0$ on $G[U]$ has entries in $[0,1]$ and weight at least $a-1$
between the parts. By the description of the connector polytope
\cite[Corollary~50.8a, (50.17)]{sch}, this vector is a convex combination
of incidence vectors of connected spanning subgraphs. Choose one according
to its coefficient and take a spanning tree $T$ in it. Then $\Pr[e\in T]\le2z_e/M_0$.

For the cut $\delta_T(Y)$ in $T$ we have $\mathbb E|\delta_T(Y)|\le2w_Y/M_0$.
As $M_0/4=2\log n$, Jensen's inequality gives
\[
 e^{-w_Y/2}\le n^{-2\mathbb E|\delta_T(Y)|}
 \le \mathbb E\,n^{-2|\delta_T(Y)|}.
\]
Each subset of tree edges occurs for two complementary sets $Y$, so
$\sum_Y n^{-2|\delta_T(Y)|}=2(1+n^{-2})^{|U|-1}$.
Taking expectations bounds the product of the two sums by
$2(1+n^{-2})^{n-1}\le2e^{1/4}<3$.
\end{proof}
\begin{lemma}[All bisets]\label{all}
Let $0<q\le1/2$. Suppose for every $X,s,t$ the probability that $G_z$ leaves some biset satisfying~\eqref{compatible} uncovered is at most $f$.
For each fixed proper biset $\bis{A}$ with $|\partial\bis{A}|<d$,
suppose that sampling each node outside its boundary independently with
probability $q$ gives a good set for $\bis{A}$ with probability at least $1/2$.
Then
\[
                 \Pr[\kappa(G_z)<d]\le 6n e^{2qd}\sqrt f .
\]
\end{lemma}
\begin{proof}
Independently of $G_z$, form $U$ by sampling each node independently
with probability $q$. If $\kappa(G_z)<d$, choose one uncovered proper biset
with boundary size below $d$ using $G_z$ alone. With probability at least
$(1-q)^d\ge e^{-2qd}$, $U$ misses its boundary. Conditional on this, $U$
is good with probability at least $1/2$. For fixed $U$, Lemma~\ref{fixedU}
gives the upper bound. Thus
\[
 \tfrac12 e^{-2qd}\Pr[\kappa(G_z)<d]\le \Pr[\mathcal D_U]\le 3n\sqrt f . \qedhere
\]
\end{proof}

In both applications $d\le L=pK$. We choose $q$ so that $f\le e^{-8qL}$
and $qL\ge\log(6n)$. Then Lemma~\ref{all} gives
$\Pr[\kappa(G_z)<d]\le6n e^{-2qL}\le e^{-qL}$.

\subsection{The choice of the node sampling probability}\label{sec:choice}
\begin{proof}[Proof of Theorem~\ref{ordinary}]
Put $L=pK$ and $d=(1-\eta)L$. We want $q$ large enough for
Lemma~\ref{good} and small enough that $f\le e^{-8qL}$. Take
\[
 a_0=(K-d)/K=1-p+p\eta,\qquad q=\eta^2/(32a_0).
\]
Since $\eta\le a_0\le1$, we have $q\le1/2$ and
$pq^2(K-d)=(\eta^2/32)^2 L/a_0=\Omega(\eta^4 L)$.
Thus for large enough $C$, Lemma~\ref{good} applies and $qL\ge\log(6n)$.

By Lemma~\ref{oneX} we may take $f=\Pr[\operatorname{Bin}(K,p)<d]$.
The sum of these $K$ independent indicators has variance $L(1-p)$.
Bernstein's inequality and $1-p+\eta/3\le2a_0$ give
\[
 f\le \exp\left(-\frac{\eta^2L}{2(1-p+\eta/3)}\right)
 \le e^{-\eta^2L/(4a_0)}=e^{-8qL}.
\]
The preceding observation gives $\Pr[\kappa(G_p)<d]\le e^{-qL}\le e^{-\eta^2L/32}$.
For $L\gg\log n$ we take $\eta=(C\log n/L)^{1/4}$. Then $\eta\to0$ and
$\eta^2L\gg\log n$.
\end{proof}

\Needspace{11\baselineskip}
\section{Orientations and packing}\label{applications}
\subsection{Random orientations}
A $k$-connected digraph has more than $k$ nodes and stays strongly connected
after fewer than $k$ node deletions.
A \textbf{uniform random orientation} uses an independent fair coin toss to direct each edge.
\begin{corollary}[Random orientation]\label{orientation}
Let $K=\kappa(G)$. For every $\varepsilon>0$, a uniform random orientation is
$k$-connected with high probability if $K\ge(2+\varepsilon)k$ and
$k\ge C_\varepsilon\log n$. For $K\gg\log n$ its connectivity is at least $(1/2-o(1))K$ with high probability.
\end{corollary}

For a \emph{fixed ordered pair} $s,t$, a uniform orientation and $G_{1/2}$ give
the same distribution of the maximum number of internally disjoint $st$-paths.
We prove this identity of Kozma and Moran~\cite[Introduction, item~3]{km}.
For edge connectivity see~\cite[Lemma~6.2]{kar}.
\begin{lemma}\label{identity}
For fixed distinct $s,t$ and $h\ge1$, the number of orientations with
at least $h$ internally disjoint directed $st$-paths equals the number of
spanning subgraphs with at least $h$ internally disjoint $st$-paths.
\end{lemma}
\begin{proof}
Replace the choices for each edge $e$ (absent or bidirected) by its two
orientations, one edge at a time. Fix all other choices. We show that the number of choices
giving at least $h$ paths is unchanged. Let $h_0,h_1$ be the
maximum path counts with $e$ absent and bidirected. Both oriented counts
lie in $[h_0,h_1]$. If $h_0=h_1$ we are done. Otherwise $h_1$ disjoint
paths use $e$ at most once, so $h_1=h_0+1$ and one direction attains $h_1$.

The other direction gives $h_0$. This is clear if $e=st$. Otherwise set aside
the arc $st$ if present, which contributes one in every case. With $e$ absent,
delete a minimum $s$--$t$ node-cut and let $W$ be the set reachable from $s$.
Only an arc leaving $W$ and avoiding the node-cut can destroy this separation.
At most one direction qualifies, so Menger's theorem gives the claim.
\end{proof}
\begin{proof}[Proof of Corollary~\ref{orientation}]
Both models have $2^{|E|}$ equally likely outcomes. For a uniform orientation
$\vec G$ and $1\le h<n$, Menger's theorem and Lemma~\ref{identity} give, by
summing over ordered pairs,
\[
 \Pr[\vec G\text{ is not }h\text{-connected}]
 \le n(n-1)\Pr[\kappa(G_{1/2})<h].
\]
For $h=k$ and $\eta=\varepsilon/(2+\varepsilon)$ we have $(1-\eta)K/2\ge k$.
By Theorem~\ref{ordinary} the bound is at most $n^2e^{-\eta^2K/64}\le n^{-3}$ for large $C_\varepsilon$.
If $K\gg\log n$, take $\eta=(2C\log n/K)^{1/4}$ and $h=\ceil{(1-\eta)K/2}$.
The factor $1/2$ is sharp by the average outdegree in $K_{K+1}$.
\end{proof}
\subsection{Packing and removable spanning trees}\label{sec:pack}
What connectivity suffices for $r$ $k$-connected spanning subgraphs
and $t$ spanning trees, all edge-disjoint?
For $t=0$ and fixed $k$, Garamv\"olgyi et al.~\cite[Theorem~1.6]{gjkv} proved that
a bound linear in $r$ suffices, settling~\cite[Conjecture~5.10]{gjk}.
Bai et al.~\cite[Abstract]{bby} attained the coefficient $k(k+1)$
suggested in~\cite[after Theorem~5.11]{gjk}. Their bound $rk(k+1)+2t$
holds even for $k$-rigid spanning subgraphs.
\begin{corollary}[Packing and removable spanning trees]\label{pack}
Let $K=\kappa(G)$. Take integers $k,r\ge1$, $t\ge0$.
\begin{enumerate}[label=\textup{(\roman*)},leftmargin=2.3em,nosep]
\item For $\varepsilon>0$, if $K-2t\ge(1+\varepsilon)rk$ and $k\ge C_\varepsilon\log n$, then $G$ contains
$r$ $k$-connected spanning subgraphs and $t$ spanning trees, all pairwise
edge-disjoint. For $t=0$, assigning each edge independently and uniformly
to one of $r$ parts works with high probability.
\item If $(K-2t)/r\gg\log n$, such a packing exists with $k=(1-o(1))(K-2t)/r$.
In particular, if $K-2t\gg\log n$, we can delete the edges of $t$ edge-disjoint
spanning trees and retain node connectivity at least $(1-o(1))(K-2t)$.
\item In $K_{K+1}$ every such packing satisfies $rk+2t\le K$.
\end{enumerate}
\end{corollary}
\begin{proof}
For (i) put $\eta=\varepsilon/(2+\varepsilon)$. Take $p=1$ if $t=0$ and
$p=(K-2t)/((1+\eta)K)\le1$ otherwise. Assign each edge of $G_p$ independently
and uniformly to one of $r$ parts. Each has the distribution of $G_{p/r}$.
By Theorem~\ref{ordinary} and a union bound over $r\le n$ parts, with high
probability each has connectivity at least $(1-\eta)pK/r\ge k$.

Suppose $t>0$. Every cut has expected size at least $pK$ in $G_p$.
By Karger's theorem~\cite[Theorem~2.1]{kar}, with high probability $G_p$
takes at most a fraction $(1+\eta)p$ of every cut.
Thus every cut has at least $[1-(1+\eta)p]K=2t$ edges outside $G_p$.
By Nash-Williams--Tutte~\cite[p.~878]{sch}, $G-E(G_p)$ contains $t$ edge-disjoint
spanning trees. A union bound gives both guarantees with high probability.

For (ii) repeat the argument with $\eta=(2Cr\log n/(K-2t))^{1/4}=o(1)$.
For (iii), the trees use $tK$ edges of $K_{K+1}$ and the other subgraphs need at least one.
Thus $2t<K+1$, so deleting the trees leaves average degree $K-2t+2t/(K+1)<K-2t+1$.
The union of the $r$ subgraphs has minimum degree at least $rk$, so $rk\le K-2t$.
\end{proof}

\medskip\noindent
\textbf{Remark (balanced and rainbow packings).}
The proof of Theorem~\ref{ordinary} does not require full independence of the edges.
Partition $E$ into \textbf{groups}. In Corollary~\ref{pack}(i) and (ii) we can divide
all edges outside the trees among the $r$ subgraphs so that, for each group,
the numbers of its edges in any two subgraphs differ by at most one.
If the groups are color classes of size at most $r$, each of the $r$ subgraphs
is \textbf{rainbow}, containing at most one edge of each color.
\begin{proof}
Let $t=0$. Split each group into sets of $r$ edges and at most one smaller set.
Independently for each set, assign its edges uniformly to distinct parts.
Each full set gives one edge to every part.

Fix a part $R$. The proof of Theorem~\ref{ordinary} uses edge independence in
two places. In Lemma~\ref{oneX}, a set containing $a$ of the $K$ marked edges
gives $R$ one of them with probability $a/r$. The indicators for different
sets are independent. Their sum has mean $K/r$ and variance at most
$(1-1/r)K/r$, so Bernstein's inequality in Section~\ref{sec:choice} gives the
same bound. Also, $R$ misses $a\ge1$ specified edges of one set with probability
$1-a/r\le(1-1/r)^a$. Multiplying over sets gives
$\Pr[R\cap F=\varnothing]\le(1-1/r)^{|F|}$ for every nonempty edge set $F$,
as needed in Lemma~\ref{fixedU}. Thus the proof applies with $p=1/r$.
Take a union bound over the parts.

For $t>0$ in (i), choose $\delta>0$ with $(1+\delta)^2<1+\varepsilon$.
For large $k$, $(1+\delta)\ceil{(1+\delta)rk}\le K-2t$.
By Corollary~\ref{pack}(i) with one part and parameter $\delta$, we can delete the edges of
$t$ edge-disjoint spanning trees and retain connectivity at least $(1+\delta)rk$.
Split the remaining edges as in the $t=0$ case with parameter $\delta$, increasing
$C_\varepsilon$ if necessary. In (ii) first retain connectivity
$(1-o(1))(K-2t)$ by deleting the trees, then apply the $t=0$ case to the remainder.

For nonnegative costs, sort each group by decreasing cost and take consecutive sets.
The edge a part receives from any set after the first costs at most the edge any
other part received from the preceding set. Thus within each group the costs of any two
parts differ by at most its largest edge cost.
\end{proof}

\section{A question of Lov\'asz}\label{three}
\begin{theorem}[A negative answer to the question of Lov\'asz]\label{small}
For every $k\ge3$ and $n\ge6(2k-1)$ there is a graph $G$ on $n$ nodes
with $\kappa(G)=2k-1$ in which the maximum connectivity of a spanning
bipartite subgraph is $k-1$.
\end{theorem}
For $X\subseteq V$ let $\boldsymbol{G[X,\overline X]}=(V,\delta(X))$,
where $\overline X=V\setminus X$. An edge \textbf{crosses}
if it belongs to $\delta(X)$. The maximum connectivity of a spanning
bipartite subgraph of $G$ is
\[
  \boldsymbol{\bip(G)}=\max_{X\subseteq V}\kappa(G[X,\overline X]).
\]
Indeed, the two parts of any spanning bipartite subgraph give a cut
containing all its edges. In the graphs of Theorem~\ref{small},
$\bip(G)=k-1<(2k-1)/2=\kappa(G)/2$.
Thus even a cut maximizing node connectivity can lose more than half of it.

A maximum cut contains at least half the edges of every cut $\delta(Y)$,
since otherwise replacing $X$ by $X\triangle Y$ increases its size.
Thus every $(2k-1)$-edge-connected graph has a $k$-edge-connected
spanning bipartite subgraph. Yuster~\cite{yuster} attributes this fact to
Thomassen. Lov\'asz~\cite[p.~434]{lovasz} asked whether the same holds for
node connectivity. The accompanying remark notes that it does for $k=1,2$.
Use a spanning tree
for $k=1$. For $k=2$ and $n\ge5$ see~\cite[Proposition~3.1]{yuster}.
For $n=4$ the only $3$-connected graph is $K_4$, which has a spanning cycle.

For two $k$-connected bipartite graphs joined by a matching of size $2k-1$,
swapping the parts of one if needed makes at least $k$ matching edges
cross~\cite[Lemma~2.2]{yuster}. With three blocks we arrange for $k$ crossing
edges to meet only $k-1$ nodes of one block by reusing a matching endpoint.
\begin{proof}[Proof of Theorem~\ref{small}]
Put $D=2k-1$. Take three copies of $K_{D,D}$ with parts
$L_i,R_i$, indexed modulo three. Call each copy a \textbf{block}.
An edge is \textbf{internal} if both ends are in one block and
\textbf{external} if it leaves a block. Partition $L_i$ into $A_i,B_i$
of size $k-1$ and a singleton $\{y_i\}$. Choose $b_i\in B_i$ and
$x_i\in R_i$. Match $A_i$ perfectly to $B_{i+1}$ and add $x_i b_{i-1}$.

The two matchings and $x_i b_{i-1}$ give $D$ disjoint edges leaving block $i$.
After fewer than $D$ deletions each block stays connected and has an edge to another.
Hence all three are joined. As $y_1$ has degree $D$, $\kappa(G)=D$.

Suppose $G[X,\overline X]$ has minimum degree at least $k$. Write
$\boldsymbol{\chi(v)}=1$ if $v\in X$ and $0$ otherwise. Let $\chi_i$
be the majority value of $\chi$ on $L_i$. Every node of
$R_i\setminus\{x_i\}$ has exactly $L_i$ as its neighborhood in $G$,
so its value must be $1-\chi_i$. A node of $L_i\setminus\{b_i\}$ with
that value would have at most two neighbors across the cut, $x_i$
and one external neighbor. Thus these nodes have value $\chi_i$.
Now $x_i$ must have value $1-\chi_i$, since otherwise it has at most
$b_i,b_{i-1}$ across the cut. Finally $b_i$ has value $\chi_i$ since it
has only two external neighbors.

If all $\chi_i$ agree, the only crossing edges leaving block $i$ are
$x_i b_{i-1}$ and $x_{i+1}b_i$. Delete $x_i,b_i$ to separate it.
Otherwise choose $i$ with $\chi_{i-1}\ne \chi_i=\chi_{i+1}$.
Only the matching into $B_i$ and $x_{i+1}b_i$ cross at this block
(Figure~\ref{f:three}). The extra edge ends at a node already used by
the matching. Thus $k$ of the $2k$ external edges cross, but deleting
the $k-1$ nodes of $B_i$ separates the block.

For larger orders add nodes with neighborhood $L_0$, preserving $D$-connectivity.
Each has value $1-\chi_0$, giving no new crossing neighbor to a left node of that value.
Thus the argument and the same node-cut still give $\bip(G)\le k-1$.

For equality put $L_0,L_1,L_2$ on sides $0,1,0$, each $R_i$ opposite
$L_i$, and any added nodes opposite $L_0$. All internal edges and both
matchings from $A_0$ to $B_1$ and from $A_1$ to $B_2$ cross. Fewer than
$k-1$ deletions leave each block connected and an edge of each matching.
\end{proof}
\begin{center}
\begin{tikzpicture}[font=\small,x=1cm,y=1cm,
box/.style={draw,rounded corners=1.6pt,inner sep=4pt,minimum width=1.02cm,fill=white},
cross/.style={line width=.9pt,draw=ink},
miss/.style={dashed,black!70,line width=.65pt}]
\foreach \x/\id/\sg in {0/i-1/0,5/i/1,10/i+1/1} {
 \draw[rounded corners=3pt,black!55] (\x-1.74,-.92) rectangle (\x+1.74,.91);
 \node[fill=white,inner sep=2pt] at (\x,.91) {Block $\id$ ($\sg$)};
}
\node[box] (A0) at (.86,.36) {$A_{i-1}$};
\node[box,fill=paper,draw=ink,minimum height=1.08cm] (B1) at (4.14,.02) {\shortstack{$B_i$\\[3pt]$\scriptstyle b_i$}};
\node[box] (A1) at (5.86,.36) {$A_i$};
\node[box] (B2) at (9.14,.36) {$B_{i+1}$};
\node (b0) at (.86,-.57) {$b_{i-1}$};
\node (x1) at (5.86,-.62) {$x_i$};
\node (x2) at (9.14,-.2) {$x_{i+1}$};
\coordinate (target) at ([yshift=.34cm]B1.west);
\draw[cross] ([yshift=1.2pt]A0.east)--node[above]{$k-1$}([yshift=1.2pt]target);
\draw[cross] ([yshift=-1.2pt]A0.east)--([yshift=-1.2pt]target);
\draw[miss] ([yshift=1.2pt]A1.east)--node[above]{$k-1$}([yshift=1.2pt]B2.west);
\draw[miss] ([yshift=-1.2pt]A1.east)--([yshift=-1.2pt]B2.west);
\draw[miss] (b0.south) to[out=-27,in=-153] (x1.south);
\draw[cross] (4.39,-.2)--(x2);
\end{tikzpicture}\par\nopagebreak
\refstepcounter{figure}\label{f:three}\par
\begin{minipage}{.94\linewidth}\small
\textbf{Figure \thefigure.} External edges at block $i$ for $(\chi_{i-1},\chi_i,\chi_{i+1})=(0,1,1)$. Solid edges cross. Dashed edges do not.
The double lines are matchings. The extra crossing edge ends at $b_i\in B_i$.
\end{minipage}
\end{center}
In Section~\ref{cycle} we show that even $2k$-connectivity need not suffice.
Appendix~\ref{order} gives smaller examples.

\par\medskip\pdfbookmark[1]{Further results}{further}
{\centering\Large\bfseries Further results\par}
\nopagebreak\medskip\hrule\nopagebreak\smallskip
\section{The biset LP and fractional sampling}\label{fractional-sec}
If each edge $e$ has a fractional value $x_e$, how much connectivity
remains when we retain it independently with probability $px_e$?
We first specify the constraints on $x$. Then we show why even at $p=1$
the answer depends on a matching problem.

For an integer requirement $1\le K<n$ consider the \textbf{biset LP}
for a $K$-connected spanning subgraph. We write $x(F)=\sum_{e\in F}x_e$.
\begin{equation}\label{lp}
 0\le x_e\le1,\qquad x(\delta(\bis{A}))\ge K-|\partial\bis{A}|
            \quad\text{for every proper biset }\bis{A}.
\end{equation}
This is the biset LP of~\cite[Section~2]{n22}, based on the set-pair
formulation of Frank and Jord\'an~\cite{fj}.
The incidence vector of a $K$-connected spanning subgraph satisfies~\eqref{lp}.
After deleting $\ell<K$ nodes it is still $(K-\ell)$-connected, so every
cut of the remaining graph contains at least $K-\ell$ edges. Conversely,
an integral solution covers every proper biset with boundary size less
than $K$, which suffices for $K$-connectivity. The same argument shows that
the support of any feasible $x$ is $K$-connected.

We use a flow formulation both to solve this LP and to obtain the paths
needed in Lemma~\ref{fixed}. For each ordered pair $s,t$ of distinct nodes,
require a separate $st$-flow of value $K$. Split every other node $v$
into $v_{\rm in},v_{\rm out}$ joined by a directed edge of capacity one.
Direct it from input to output. Replace each original edge by a directed edge in each direction, from output to input, each
of capacity $x_e$. At $s,t$ the input and output coincide.

In a minimum cut, if an input is on the sink side, move its output there
as well. This cannot increase the capacity. The nodes wholly on the source
side form $A$, those split by the cut form $\partial\bis{A}$, and those
wholly on the sink side form $A^*$. The capacity is
$|\partial\bis{A}|+x(\delta(\bis{A}))$. Conversely, every proper biset
gives such a cut for $s\in A$, $t\in A^*$. Thus max-flow min-cut gives a
polynomial-size formulation of~\eqref{lp}.

\subsection{Matchings and the correlation gap}\label{sec:matching}
To separate two cliques we must delete an endpoint of each joining edge.
Two joining edges with a common endpoint cost just one deletion.
For example, in Figure~\ref{fig:cliques} take $K=1$ and replace the joining edge
by two such edges. Keep each independently with probability $1/2$. The expected
number retained is one, but the expected number of deletions needed is only
$3/4$, the probability of retaining at least one edge. More generally, a
\textbf{vertex cover} is a set of nodes meeting every edge. In a bipartite
graph its minimum size equals the maximum matching size by K\H{o}nig's theorem.

A \textbf{fractional matching} is a vector $y\ge0$ with $y(\delta(v))\le1$
for all $v$. Write $\boldsymbol{\nu}$ for the maximum matching size and
$\boldsymbol{\|y\|_1}=\sum_e y_e$. Over all nonzero fractional matchings $y$
on finite simple bipartite graphs $G$, define
\begin{equation}\label{gamma}
    \boldsymbol{\gamma(p)}=\inf_y \frac{\mathbb E[\nu(G_{p y})]}{p\|y\|_1}.
\end{equation}
Thus $\gamma(1)$ is the \textbf{unweighted correlation gap} for bipartite
matchings, the infimum of expected matching size divided by total fractional value.
\begin{theorem}[Fractional sampling]\label{fractional}
Let $x$ satisfy~\eqref{lp}, $0<p\le1$ and $L=pK$. If $L/\log n\to\infty$,
then with failure probability smaller than every inverse polynomial,
\[
                 \kappa(G_{px})\ge\bigl(\gamma(p)-o(1)\bigr)L.
\]
For each fixed $p$ the coefficient is best possible for this sampling
rule applied to an arbitrary feasible vector $x$. At $p=1$, if $\max_e x_e=o(1)$, the sharp coefficient is
$\alpha=2-2\omega-\omega^2=0.5440619\ldots$, where
$\omega=e^{-\omega}$.
\end{theorem}
Nuti and Vondr\'ak~\cite[Theorem~2]{nv} find a matching in $G_y$ containing each $e$
with probability at least $0.509y_e$. Summing gives $\gamma(1)\ge0.509$.
We do not determine $\gamma(1)$ exactly.

For $0<p\le1$ we have $\max\{\gamma(1),1-p\}\le\gamma(p)\le1-p/4$.
The two-edge star above, now with sampling probabilities $p/2$, gives
the upper bound. For $0<\sigma\le p$, keep each edge of $G_{py}$ independently
with probability $\sigma/p$. This preserves that fraction of a fixed maximum
matching in expectation, so $\gamma(\sigma)\ge\gamma(p)$.

For the lower bound $1-p$, delete one edge from each incident pair
of sampled edges that still survives. With $d_y(v)=y(\delta(v))$, the expected number
of pairs is at most $\tfrac12 p^2\sum_v d_y(v)^2\le p^2\|y\|_1$.
The expected matching size is at least $p(1-p)\|y\|_1$.
\Needspace{10\baselineskip}
\section{Proof of the fractional sampling bound}\label{sec:transfer}
Let $x$ satisfy~\eqref{lp} and $0<\sigma\le1$. We verify the two hypotheses of
Lemma~\ref{all} for edge probabilities $\sigma x_e$.
\par\smallskip\noindent\refstepcounter{table}\label{tab:proof}%
{\small\textbf{Table \thetable.} The two estimates for equal and fractional edge probabilities.}
\par\nopagebreak\smallskip\noindent
{\small\setlength{\tabcolsep}{2pt}\renewcommand{\arraystretch}{1.2}%
\begin{tabular*}{\linewidth}{@{}l@{\extracolsep{\fill}}ll@{}}
\hline
\textbf{What we fix} & \textbf{Equal probabilities} & \textbf{Probabilities $\sigma x_e$}\\\hline
$X,s,t$ & Disjoint paths (Lemma~\ref{oneX}) & Flow and a matching (Lemma~\ref{fixed})\\
A biset $\bis{A}$ & Node sampling (Lemma~\ref{good}) & Averaging over subgraphs (Lemma~\ref{probe})\\
\hline
\end{tabular*}}\par\smallskip
For fixed $X$, two edges marked on different flow paths may share
an endpoint other than $s,t$. Deleting that node accounts for both.
A matching of retained marked edges requires one deletion per edge.
This is where $\gamma(p)$ enters. Lemma~\ref{tail} bounds the probability
of a small matching.

For a fixed biset, we must find enough weight in the cuts of $G[U]$
and on edges from each remaining node outside $U$ into $U$.
Lemma~\ref{root} lets us average over connected spanning subgraphs.
Their connectivity need only be a constant fraction of the requirement,
since here we need weight $8\log n$, independently of the size of the
matching. Thus the factor four in Lemma~\ref{root} does not divide
the final connectivity bound.

\begin{lemma}\label{fixed}
Let $x$ satisfy~\eqref{lp}, $0<\sigma\le1$, $s\in X\subseteq V$ and $t\in V\setminus X$.
There is a vector $0\le y\le x$ supported on $\delta(X)$ such that
\[
             \sum_e y_e=K,\qquad y(\delta(v))\le1\quad(v\ne s,t).
\]
In $G_{\sigma y}$ let $M$ be the maximum number of edges that are pairwise
disjoint except possibly at $s,t$, and put $\mu=\mathbb E M$. For
$0<d\le\mu$, the probability that $G_{\sigma x}$ leaves uncovered some
biset $\bis{A}$ with
$s\in A\subseteq X\subseteq A^+$, $t\in A^*$ and $|\partial\bis{A}|<d$
is at most $\exp(-(\mu-d)^2/(2\mu))$.
\end{lemma}
\begin{proof}
Decompose the $K$ units of $st$-flow from Section~\ref{fractional-sec} into
paths, discarding cycles. As in Figure~\ref{fig:path}, mark the first edge
leaving $X$ on each path. Let $y_e$ be the total flow on paths on which we marked $e$.
All these paths traverse $e$ in the same direction, so $y_e\le x_e$.
We marked one edge per path, and at most one unit of flow passes through
any node other than $s,t$.

Replace each of $s,t$ by a separate copy for each incident marked edge.
Even if $st$ is marked, it remains a single edge. Now $y$ is a fractional
matching in a bipartite graph and $M$ is the maximum matching size after
sampling its edges.

From $G_{\sigma x}$ retain each sampled edge $e$ independently with
probability $y_e/x_e$. Edges with $x_e=0$ never occur. Each edge now
has probability $\sigma y_e$, so the resulting subgraph has the distribution of
$G_{\sigma y}$ before splitting $s,t$. If $G_{\sigma x}$ leaves such a biset uncovered,
every sampled marked edge must meet $\partial\bis{A}$. Indeed, any edge of $\delta(X)$
avoiding the boundary joins $A$ to $A^*$. Since $s,t$ are outside the
boundary, a matching of size $M$ requires $M$ distinct nodes of
$\partial\bis{A}$. Apply Lemma~\ref{tail} to $\Pr[M<d]$.
\end{proof}

\begin{lemma}\label{tail}
Include each edge of a graph in a set $F$ independently with an arbitrary
probability depending on the edge. Let $M=\nu(F)$ be the maximum size of a
matching in $F$, and let $\mu=\mathbb E M>0$. Then for $0\le h\le\mu$,
\[
                         \Pr[M\le\mu-h]\le e^{-h^2/(2\mu)} .
\]
\end{lemma}
\begin{proof}
For each edge $e$ let $M_e$ be the maximum matching size after omitting
$e$. Then $M_e$ depends only on the other edge choices, and
$0\le M-M_e\le1$. If $M-M_e=1$, every maximum matching contains $e$.
Fixing any one maximum matching therefore gives
$\sum_e(M-M_e)\le M$. The lower-tail inequality for self-bounding
functions~\cite[Theorem~1]{blm} with $(a,b)=(1,0)$ gives the assertion.
\end{proof}

\subsection{Sampling nodes for a fixed biset}

We first express the fractional solution as a convex combination of spanning subgraphs.
Only Section~\ref{sec:budget} needs the algorithmic part of the next lemma.

\begin{lemma}\label{root}
Let $K\ge3$. Every feasible solution $x$ to the biset LP~\eqref{lp}
is a convex combination of incidence vectors of $\ceil{K/4}$-connected
spanning subgraphs. For rational $x$ and rational costs $c\ge0$ we can
find such a subgraph of cost at most $cx$ in deterministic polynomial time.
\end{lemma}
\begin{proof}
Choose a root $s$ and put $j=\floor{(K-1)/2}$. Give each direction of
each edge $e$ capacity $x_e/2$, omitting directed edges into $s$. Since
$x(\delta(s))\ge K$, we can reduce the capacities leaving $s$ to total $j$.

For every biset $\bis{A}$ with $A\ne\varnothing$ and $s\in A^*$, the
directed edges from $A^*$ to $A$ have total capacity at least $j-|\partial\bis{A}|$.
Indeed, if $A^*=\{s\}$, at most $|\partial\bis{A}|$ units of capacity
leaving $s$ end in the boundary. Otherwise, adding $s$ to $A^+$ in~\eqref{lp}
shows that the directed edges from $A^*\setminus\{s\}$ to $A$ alone have capacity
at least $(K-|\partial\bis{A}|-1)/2\ge j-|\partial\bis{A}|$.

A digraph is \textbf{\boldmath$j$-out-connected from $s$} if it has $j$
internally disjoint paths from $s$ to each other node. By Menger's theorem,
a directed edge set has this property exactly when its incidence vector
satisfies the above inequalities. In particular, the full digraph does,
since its incidence vector dominates the capacities.

By Frank~\cite[Corollary~5.12, (38), $g\equiv1$]{frank}, these inequalities
and the bounds between zero and one describe the convex hull of incidence
vectors of $j$-out-connected spanning subgraphs rooted at $s$.
In a convex combination giving the capacity vector, each subgraph uses
at least $j$ edges leaving $s$. The average is $j$, so each with positive coefficient uses exactly $j$.

For $j=1$ the underlying graph is connected since $s$ reaches every node.
For $j\ge2$ the root has degree $j$, so the underlying graph is
$(1+\ceil{j/2})$-connected by~\cite[Lemma~3.1 and Corollary~3.2]{adnp}.
We include the argument. A node-cut $S$ of size $\ell<j$
must contain $s$, since otherwise some component after deleting $S$ has
no entering directed edge. Partition the remaining nodes into two nonempty sets
with no edge between them. Delete only $S\setminus\{s\}$.
In the digraph each set must receive at least $j-\ell+1$ directed edges, all from $s$.
Thus $2(j-\ell+1)\le j$, giving connectivity at least
$\min\{j,1+\ceil{j/2}\}\ge\ceil{K/4}$.

For example, when $K=9$ we have $j=4$. A node-cut of size two
would have to contain $s$. Deleting just its other node would leave each side
needing three directed edges from $s$, although only four directed edges leave $s$ in all.

After merging opposite directed edges the total coefficient of subgraphs containing
$e$ is at most $x_e$. Add $e$ to enough remaining subgraphs to make
this sum $x_e$, splitting a coefficient if needed. Adding edges preserves
connectivity.

Use the algorithm of Frank and Tardos~\cite[Section~5]{ft} to minimize
the outdegree of $s$ first and then cost~\cite{kn}. Charge $c_e$ per
direction of $e$ and add $1+2\sum_e c_e$ to each edge leaving $s$ to
give the outdegree priority. At the original costs the directed subgraphs
in the combination have average cost at most $cx$, so the minimum is
at most $cx$. Merging opposite directions cannot increase cost.
The algorithm need not compute the convex combination.
\end{proof}

\begin{lemma}\label{probe}
Let $x$ satisfy~\eqref{lp} and let $0<\sigma\le1$. Let $\bis{A}$ be a proper
biset with $K'=K-|\partial\bis{A}|>0$. Include each node of $V\setminus\partial\bis{A}$
in $U$ independently with probability $0<q\le1$. If $\sigma q^2 K'\ge C_2\log n$
for a sufficiently large constant $C_2$, then $U$ is good for $\bis{A}$ with
weights $\sigma x$ with probability at least $1-2n^{-3}\ge1/2$.
\end{lemma}
\begin{proof}
Adding $\partial\bis{A}$ to the outer part of each biset on the remaining
nodes shows that the restriction of $x$ satisfies~\eqref{lp} for $K'$.
Take $C_2\ge8C_1$ large enough that $K'\ge3$. By Lemma~\ref{root}
this vector is a convex combination, with coefficients $\lambda_i$, of
incidence vectors of $\ceil{K'/4}$-connected spanning subgraphs $H_i$.

For each $H_i$, apply Lemma~\ref{good} with empty boundary and weight
$\sigma/2$ per edge, using the original $n$ and
$(\sigma/2)q^2\ceil{K'/4}\ge\sigma q^2K'/8$. Use one $U$ for all $H_i$.
By linearity, the expected total coefficient of subgraphs where $U$ fails is at most
$n^{-3}$. By Markov's inequality, with probability at least $1-2n^{-3}$
the subgraphs where $U$ is good have total coefficient at least $1/2$.

Then $|U|\ge2$. Each such subgraph supplies at least $2M_0/\sigma$ edges
in every cut in (i) and from every node specified in (ii) to $U$.
Averaging gives weight at least $\sigma\cdot\tfrac12\cdot(2M_0/\sigma)=M_0$
under $\sigma x$ for all these edge sets at once.
\end{proof}

\subsection{Combining the two estimates}
\begin{lemma}[Fractional rounding]\label{round}
Let $x$ satisfy~\eqref{lp}, $0<p\le1$, $L=pK$, $0<\varepsilon<1/2$ and
$\beta=\gamma(p)$. For $p=1$ and $\max_e x_e=o(1)$ we may take
$\beta=\alpha-o(1)$. If $\varepsilon^4L\ge C\log n$ for sufficiently large $C$, then
\[
 \Pr\big[\kappa(G_{(1-\varepsilon)p x})<
 ((1-\varepsilon)\beta-\varepsilon)L\big]\le e^{-\varepsilon^2 L/16}.
\]
\end{lemma}
\begin{proof}
Put $\sigma=(1-\varepsilon)p$ and $d=\beta\sigma K-\varepsilon L$.
Assume $d>0$. For each $X,s,t$ in Lemma~\ref{fixed}, we have
$\mu\le\sigma K\le L$ and $\mu\ge\gamma(\sigma)\sigma K\ge\gamma(p)\sigma K$
by~\eqref{gamma} and monotonicity. For $p=1$ and $\max_e x_e=o(1)$
apply Nuti and Vondr\'ak~\cite[Theorem~1]{nv} to $\sigma y$ since
$\sigma y_e\le x_e$. Thus $\mu\ge d+\varepsilon L$ in both cases,
so Lemma~\ref{fixed} gives $f=e^{-\varepsilon^2L/2}$ as an upper bound.

Take $q=\varepsilon^2/16$, so $f=e^{-8qL}$. The two-edge star
(or the value of $\alpha$) gives $p\beta\le3/4$, hence $K-d\ge K/4$.
As $\sigma\ge p/2$, we have $\sigma q^2(K-d)=\Omega(\varepsilon^4 L)$.
For large enough $C$, Lemma~\ref{probe} applies and $qL\ge\log(6n)$.
By the observation after Lemma~\ref{all}, the failure probability is
at most $e^{-qL}=e^{-\varepsilon^2L/16}$.
\end{proof}
\section{Why the matching bound is sharp}\label{sharp}

\begin{proof}[Proof of Theorem~\ref{fractional}]
For $L\gg\log n$ take $\varepsilon=(C\log n/L)^{1/4}$ in Lemma~\ref{round}. Then $\varepsilon\to0$ and $\varepsilon^2L\gg\log n$.
Increasing the edge probabilities to $px_e$ preserves the connectivity
lower bound.

In Lemma~\ref{fixed}, the size of a matching gave a lower bound on the
number of nodes in the boundary. For two cliques we can reverse the
argument. By K\H{o}nig's theorem the bipartite graph of edges between
them has a minimum vertex cover of size equal to its maximum matching size.
Deleting this cover separates the cliques provided that each retains a node.

Fix $p$ and a rational fractional matching $y$ on a bipartite graph,
with $\rho=\sum_e y_e>0$. Put $N$ disjoint copies of this graph between
two cliques, one part of each copy in each clique. Choose $N$ so that
$K=N\rho$ is an integer. Give each clique more nodes than both $K$ and
the total number of nodes in the copies, still using $O_y(K)$ nodes
in all. Give all edges within the cliques value one and use $y$ on each
copy.

To check~\eqref{lp}, consider a proper biset $\bis{A}$ with
$\ell=|\partial\bis{A}|<K$. If one clique meets both $A$ and $A^*$,
its edges between these sets have total value at least $K-\ell$.
Otherwise, after deleting the boundary, one clique lies in $A$ and the
other in $A^*$. Each deleted node removes at most one unit of value
between the cliques. Hence $x(\delta(\bis{A}))\ge K-\ell$ in either case.

In $G_{px}$ the minimum vertex cover of the sampled edges between the
cliques has size distributed as a sum of $N$ independent copies of
$\nu(G_{py})$ on the original bipartite graph. Dividing by $pK$ and
letting $N$ grow gives convergence in probability to
$\mathbb E[\nu(G_{py})]/(p\rho)$. Rational matchings suffice in~\eqref{gamma}
by approximating each entry from below and using continuity. Thus no
larger coefficient than $\gamma(p)$ is possible.

For $p=1$ and $\max_e x_e=o(1)$ use two cliques of order $K^2+1$
joined by a complete bipartite graph on $K$ nodes in each clique. Give
every edge value $1/K$. In the first case above the clique contributes
at least $(K^2-\ell)/K\ge K-\ell$. In the second case each node still
removes at most one unit between the cliques. Thus~\eqref{lp} holds.
The sampled bipartite graph has maximum matching size $(\alpha+o(1))K$
with probability tending to one by Bollob\'as and Brightwell~\cite[Theorem~14]{bb},
as stated in~\cite[Lemma~7]{bgms}, and K\H{o}nig's theorem.
Deleting a minimum cover gives the desired upper bound.
\end{proof}

\para{Sharpness at an LP optimum}
In both examples, charge one for each edge between the cliques and zero
inside them, and set $B=K$. The cut between the cliques bounds the LP
requirement by $K$. The joining edges have a fractional matching of value
$K$, hence a matching of size $K$ by bipartite matching integrality.
Together with both cliques it gives a $K$-connected graph of cost $K$.
Thus $K_B=K$ and $x$ is optimal. The examples concern independent sampling
from a supplied optimum. In fact, the integral solution just described is another optimum, and
sampling it at $p=1$ retains connectivity $K$ with certainty.

\section{Budgeted node connectivity}\label{sec:budget}
We maximize node connectivity under a budget on the edge costs.
Section~\ref{joint} adds the requirement that the output be bipartite.
\par\smallskip\noindent
{\setlength{\fboxsep}{6pt}\fbox{\begin{minipage}{\dimexpr\linewidth-2\fboxsep-2\fboxrule\relax}
\textbf{Budgeted Connected Subgraph}\par
\textbf{Input.} A graph $G=(V,E)$, nonnegative rational edge costs $c_e$
and a rational budget $B\ge0$.\par
\textbf{Output.} A spanning subgraph $(V,J)$ of maximum node connectivity
subject to $\sum_{e\in J}c_e\le B$.
\end{minipage}}}\par\smallskip\noindent
We write $\boldsymbol{K_B}$ for the optimum and $\boldsymbol{b_B}$ for the
bipartite optimum. With unit costs the unrestricted problem is
\textbf{Maximum Connectivity \boldmath$m$-Edge Subgraph}, where $m=\floor{B}$.

For unit costs Nutov~\cite[Theorem~2(iii) and the discussion following it]{n13}
finds a spanning subgraph with at most $B$ edges and connectivity at least
$K_B-1$. For arbitrary costs consider the LP scaling argument of Nutov
and Cohen~\cite[Table~1]{nc}. For any integer $1\le t\le K_B$, multiply the
incidence vector of an optimal solution by $t/K_B$. This gives a feasible
solution of~\eqref{lp} for requirement $t$, since
$(t/K_B)(K_B-a)\ge t-a$ for every boundary size $a$. The optimum LP
cost for $t$ is therefore at most $tB/K_B$.

Consequently a cost ratio $R$ relative to this LP gives connectivity $t$
within budget whenever $Rt\le K_B$. Try all $t$ and keep the best feasible
output. In particular, Nutov~\cite[Theorem~1]{n22} gives
\[
 R=4+2/\ell\qquad\text{if}\qquad n\ge 2^{\ell-1}t^{2\ell+1}
 \quad(\ell\ge1\text{ an integer}).
\]
For $K_B\to\infty$ with $\log K_B=o(\log n)$ we can take $\ell\to\infty$
slowly and $t=\floor{K_B/R}$. For all $1\le t<n$, Belgi and
Nutov~\cite[Theorem~1, LP~(1) and Section~7]{bn} give $R=23$ relative to
the same undirected biset LP. We round directly under the budget.

\begin{corollary}[Budgeted connectivity]\label{budget}
The following guarantees hold in polynomial time within budget.
\begin{enumerate}[label=\textup{(\roman*)},leftmargin=2.3em,nosep]
\item A deterministic algorithm achieves connectivity at least $\ceil{K_B/4}$.
\item A randomized algorithm achieves connectivity at least $K_B/1.97$
for $K_B\ge C_0\log n$, and at least $(\gamma(1)-o(1))K_B$ for $K_B\gg\log n$,
with high probability. Here $C_0$ is an absolute constant.
\end{enumerate}
Both bounds in \textup{(ii)} also hold with upper degree bounds, with
$K_B$ defined subject to those bounds.
\end{corollary}
Put $\boldsymbol{cx}=\sum_e c_e x_e$. Solve~\eqref{lp} with $cx\le B$ for the largest feasible integer $K$.
Choose each edge independently with probability $(1-\varepsilon)x_e$.
Discard samples of cost above $B$. Repeat and keep the most connected feasible
graph. The node set $U$ appears only in the proof of the sampling theorem.

\begin{proposition}[Rounding at LP cost]\label{cost}
Given a rational $x$ satisfying~\eqref{lp} with $K\gg\log n$, we can obtain
cost at most $cx$ and connectivity at least $(\gamma(1)-o(1))K$ with high
probability in randomized polynomial time. If $\max_e x_e=o(1)$ the
coefficient can be taken to be $\alpha$.
\end{proposition}
\begin{proof}
Take $\varepsilon\to0$ slowly enough that $\varepsilon^4 K\gg\log n$.
Sample $G_{(1-\varepsilon)x}$. Its expected cost is
$(1-\varepsilon)cx$, so Markov's inequality gives
\[
 \Pr[\text{cost}\le cx]\ge\varepsilon .
\]
This also holds when $cx=0$. The quantitative form of
Theorem~\ref{fractional} (Lemma~\ref{round} with $p=1$) gives the
connectivity bound except with probability $o(\varepsilon)$.
Subtracting this error leaves success probability at least $\varepsilon/2$.
Cost and connectivity need not be independent.

\para{Implementation}
Choose a power of two $\varepsilon=\Theta((\ceil{\log_2 n}/K)^{1/5})$, capped at $1/4$.
Here and in the packings below, round each assignment probability down to
$O(\log n)$ binary places, leaving the edge unselected with the remaining
probability. With enough places, the total loss over at most $n^3$ assignments
is at most $n^{-8}=o(\varepsilon)$, which bounds the probability of changing
a trial. Repeat independently $O(\varepsilon^{-1}\log n)$ times and use
minimum node-cuts to select a feasible trial of largest minimum connectivity.
If none qualifies, return empty spanning subgraphs.
\end{proof}
\para{Comparison with edge connectivity}
Can one bound the loss in connectivity at LP cost by an additive constant?
For edge connectivity the known additive losses are ten
in~\cite{hkz}, four in~\cite{nc}, and two for even requirements and three
for odd requirements in~\cite{ks,n25}. Fu, Klein and Koh~\cite{fkk}
obtain two-edge-connectivity from fractional three-edge-connectivity.

\para{Additional constraints}
The algorithm can also respect upper bounds on the node degrees. More
generally, suppose that $x$ satisfies $n^{O(1)}$ constraints
$\sum_e a_{ie}x_e\le B_i$ with nonnegative rational data such that
$K\max_e a_{ie}\le B_i$. Then the output can be required to satisfy all
of them. Discard any trial that violates a constraint.

Drop trivial constraints and divide each remaining inequality by its
largest coefficient. The resulting coefficients lie in $[0,1]$ and
the right side $B_i'$ is at least $K$. The mean left side is at most
$(1-\varepsilon)B_i'$, so a weighted Chernoff bound gives violation
probability at most $\exp(-\varepsilon^2 B_i'/3)$. Summing over the
constraints gives $o(\varepsilon)$ and the preceding proof applies. Upper
degree bounds qualify since $x(\delta(v))\ge K$ by~\eqref{lp}. The cost constraint has no
restriction on its largest coefficient.
\begin{proof}[Proof of Corollary~\ref{budget}]
Test all $1\le K<n$ by the flows of Section~\ref{fractional-sec}, with
the budget and any degree bounds. If none is feasible, return the empty
graph. Otherwise the largest feasible $K$ is at least $K_B$.
Without degree bounds, Lemma~\ref{root} gives the deterministic
guarantee at cost at most $cx$ for $K\ge3$. For $K\le2$ use a minimum
spanning tree if it costs at most $B$ and the empty graph otherwise. Such a tree exists whenever $K_B>0$.

Proposition~\ref{cost} and the preceding degree estimate give the asymptotic
bound. For the fixed ratio, also run the algorithm with a fixed
positive dyadic $\varepsilon$ small enough that
\[
  (1-\varepsilon)\gamma(1)-\varepsilon
  \ \ge\ (1-\varepsilon)0.509-\varepsilon\ >\ 1/1.97 .
\]
Choose $C_0$ large enough that $K\ge C_0\log n$ implies
$\varepsilon^4K\ge C\log n$ and
$e^{-\varepsilon^2K/16}+n e^{-\varepsilon^2K/3}+n^{-8}\le\varepsilon/2$.
These terms bound connectivity failure (Lemma~\ref{round} with $p=1$),
degree violations and changes due to rounding. The budget holds with probability
at least $\varepsilon$ before rounding, so each trial succeeds with probability
at least $\varepsilon/2$. Repeat as in Proposition~\ref{cost} and keep the better feasible output.
\end{proof}
For each feasible $K$, minimize $\max_e x_e$ and round a minimizer.
Keep the best feasible graph. For every $K\gg\log n$ for which the minimum
is $o(1)$, this gives connectivity at least $(\alpha-o(1))K$.

\begin{corollary}[Packing at LP cost]\label{singlepack}
For $x$ as in Proposition~\ref{cost} and an integer $r\ge1$ with
$L=K/r\gg\log n$, a randomized polynomial-time algorithm finds with
high probability $r$ edge-disjoint spanning subgraphs of total cost at
most $cx$, each of connectivity at least $(\gamma(1/r)-o(1))L$.
If $r\to\infty$ the coefficient tends to one since $\gamma(1/r)\ge1-1/r$.
\end{corollary}
\begin{proof}
Choose $\varepsilon$ as in Proposition~\ref{cost} with $L$ in place of $K$.
Select each edge independently with probability $(1-\varepsilon)x_e$.
Assign each selected edge independently and uniformly to one of the $r$
subgraphs. Each has distribution $G_{(1-\varepsilon)x/r}$. By
Lemma~\ref{round} with $p=1/r$ and a union bound over $r\le n$, the
connectivity bound fails in a trial with probability $o(\varepsilon)$.
The cost analysis and the implementation of Proposition~\ref{cost} apply
unchanged.
\end{proof}
Appendix~\ref{many} treats several budgets and degree bounds on the union.

\section{Connectivity of spanning bipartite subgraphs}\label{cycle}
For $n\ge2k$ let $\boldsymbol{f(k,n)}$ be the least $r$ guaranteeing $\bip(G)\ge k$
for all $r$-connected graphs on $n$ nodes. By Theorem~\ref{small},
$f(k,n)\ge 2k$ for $k\ge3$ and $n\ge6(2k-1)$.
Thomassen~\cite[Conjecture~7]{tho} asked if $f(k,n)$ is bounded in terms
of $k$ alone. This remains open. Delcourt and Ferber~\cite{df} proved
$O(k^3\log n)$, Yuster~\cite{yuster} gave $O(k^2\log n)$, and Gutin,
Hao and Zhou~\cite{gutin} obtained $O(k\log(n/k))$.
Christoph, Hunter and Sudakov~\cite[Theorem~1.6]{chs} proved
$\bip(G)=\Omega(\kappa(G))$ for $\kappa(G)\gg\log n$.
\begin{theorem}\label{large}
The following lower bounds hold.
\begin{enumerate}[label=\textup{(\roman*)},leftmargin=2.3em,nosep]
\item $f(k,n)>2k$ for every $k\ge8$ and $n\ge28k+1$.
\item $f(k,n)\ge\tfrac73 k-O(\sqrt{k})$ for all sufficiently large $k$ and every $n\ge 2^{k/3}$.
\end{enumerate}
\end{theorem}
The examples proving (ii) satisfy $\bip(G)/\kappa(G)\le 3/7+O(k^{-1/2})$, a loss of at least
$4/7-O(k^{-1/2})$ even for the best cut. We prove (ii) here. Appendix~\ref{order}
proves (i) and gives $f(k,k^4)\ge 2k+\Omega(\sqrt{k\log k})$ (Proposition~\ref{orders}).

\subsection{An odd cycle of blocks}
In Theorem~\ref{small}, if the graph of crossing edges has minimum
degree at least $k$, we can separate one block. Here we separate two
arcs of a cycle. A cut splits each block into two \textbf{classes}
with no internal crossing edge between them. We order the classes
cyclically. Two empty classes in nearby blocks will determine the arcs.

Fix positive integers $d,u,w$. Take an independent set $F$ of $u$ nodes
and an odd cycle of blocks $K_{D,D}$. In each block call $Q$ left nodes
\textbf{targets} and distinguish one of them. We join blocks by matchings
between consecutive blocks and by \textbf{skip edges}. After deleting
$F$, every crossing edge between the two arcs will end at one of a few
distinguished targets.
\par\smallskip\noindent
\refstepcounter{table}\label{tab:cycle}%
{\small\textbf{Table \thetable.} Parameters of the odd cycle of blocks.}
\par\nopagebreak\smallskip\noindent
{\small\setlength{\tabcolsep}{3pt}\renewcommand{\arraystretch}{1.06}%
\begin{tabular*}{\linewidth}{@{}p{.255\linewidth}@{\extracolsep{\fill}}p{.726\linewidth}@{}}
\hline
$D=2k+d$ & Required connectivity of the graph.\\
$u=|F|$ & Number of nodes outside the blocks.\\
$Q=k-u-1$ & Targets per block and size of each matching.\\
$g=u+d+2$ & Skip edges sent by each block, so $2Q+g+u=D$.\\
$w$ & Number of consecutive pairs considered in Claim~3.\\
$\ell_0=g+2w+2$ & Pairs per list entry and a bound on distinguished targets deleted.\\
$M$ & Number of subsets of $F$ in the list, counting repetitions.\\
$N=2\ell_0M+1$ & Number of blocks.\\
\hline
\end{tabular*}}\par\smallskip
Require $u+\ell_0<k$, so $g<Q$. Choose a list of $M\ge2$ subsets of $F$
with $N\ge D$ approximating every possible $F\cap X$ as in Lemma~\ref{obstruction}.
Listing all subsets gives an exact match.

Pair consecutive blocks modulo $N$ from zero, leaving block $N-1$ unpaired.
Assign each entry to $\ell_0$ successive pairs and any entry to the last
block. Write $Z_i$ for the set assigned to block $i$. Send edges to other
blocks and to $F$ from distinct nontargets. Either part has room since $2Q+g+u=D$.
\begin{itemize}[itemsep=1pt]
\item Match $Q$ left nodes to the $Q$ targets of the next block.
\item From each block of a pair $(i,i+1)$ send a skip edge to
the distinguished target of each block $i+3,\ldots,i+g+2$.
The unpaired block sends one to each block at forward distance $2,\ldots,g+1$.
Start on the left for odd distance and on the right for even distance.
\item For each $x\in F$, join block $i$ to $x$ from the left if $x\in Z_i$ and from the right otherwise.
\end{itemize}
We may enlarge one left part by adding nodes adjacent exactly to the
opposite part. The coefficient $7/3$ arises because we need $u>d$ and
$u+\ell_0=2u+d+2w+4<k$, forcing $3d<k$.

\subsection{The two cyclic orders}
The blocks determine the skip distances. The cut $X$ gives two classes per block,
\[
 C_i^1=(L_i\cap X)\cup(R_i\setminus X),\qquad
 C_i^0=(L_i\setminus X)\cup(R_i\cap X),
\]
where $L_i,R_i$ are its left and right parts. The classes form one cycle
\[
 C_0^1,C_1^0,C_2^1,\ldots,C_{N-1}^1,\quad
 C_0^0,C_1^1,C_2^0,\ldots,C_{N-1}^0 .
\]
There are $2N$ positions. Since $N$ is odd, $N$ steps take us to the other class of the same
block. We measure jumps in positions and count distinct targets in blocks.

\begin{lemma}[High connectivity]\label{connected}
The resulting graph is $D$-connected.
\end{lemma}
\begin{proof}
Partition the blocks into two nonempty sets. At least four changes
between sets around the cycle give $4Q\ge2Q+g$ disjoint matching edges
between them. Otherwise take both boundary matchings and the $g$ skip
edges from the last block of the shorter interval. Since $N>2(g+2)$,
they end beyond the first block of the longer interval, avoiding both
matchings. Add $u$ disjoint paths through $F$ between the sets, avoiding
the selected edges. Thus fewer than $D$ deletions leave all blocks joined.
Each remaining node of $F$ still sees a block since $N\ge D$.
\end{proof}

\begin{lemma}\label{obstruction}
Let $\rho_0\ge0$. Suppose every $Y\subseteq F$ differs from some listed
set $Z$ in at most $\rho_0$ elements. If $w(u-d-2\rho_0)>Q$, then $\bip(G)<k$.
\end{lemma}
\begin{proof}
Suppose $G[X,\overline X]$ is $k$-connected. An internal edge crosses exactly when both ends are in the same class.

\smallskip\noindent\textit{Claim 1. In each nonempty class at least $k$ nodes meet external crossing edges.}
Even a distinguished target receives only one matching edge and at most one
skip edge per distance, hence at most $g+2<k$ external edges. Thus a nonempty
class meets both parts. A right node has at most one external neighbor, so
its class has at least $k-1$ left nodes and at least $k$ nodes in all.
If fewer than $k$ nodes met external crossing edges, deleting them
would separate the rest of the class.

A matching or skip edge of forward distance $h$ ends on
the left. It starts on the left for odd $h$ and on the right for even $h$.
Thus if it crosses, it changes the class index exactly for odd $h$, advancing
$h$ positions in the cycle.

\smallskip\noindent\textit{Claim 2. At most $g+1$ consecutive classes are empty.}
Otherwise the preceding nonempty class sends no crossing edge forward.
Only its $Q$ targets and at most $u$ nodes adjacent to $F$ could meet
external crossing edges, contradicting Claim~1 since $Q+u=k-1$.

Choose a list entry $Z$ with $|(F\cap X)\triangle Z|\le\rho_0$ and take its
$\ell_0$ consecutive pairs.

\smallskip\noindent\textit{Claim 3. Every $w$ consecutive pairs among these include a block $i$ with $C_i^1=\varnothing$.}
An edge from $C_i^1$ to $x\in F$ crosses only if $x\in(F\cap X)\triangle Z$.
Let $v_i$ count targets in $L_i\cap X$. In $C_i^1$ at most $v_i$ nodes can
receive crossing edges from earlier blocks, and at most $Q-v_{i+1}$ can send
a crossing matching edge, since its target must lie outside $X$.

For a pair $(i,i+1)$ the skip edges to a common target have lengths
differing by one and hence start in opposite parts. At most one can
cross and start in a class of index one. Otherwise their starting nodes
would lie on opposite sides yet both be opposite the target.
Thus the $g$ common targets contribute at most $g$ starts in total.
If $C_i^1,C_{i+1}^1$ are nonempty, adding their bounds cancels $v_{i+1}$
and Claim~1 gives
\[
 2k\le v_i+2Q-v_{i+2}+g+2\rho_0,\qquad v_i-v_{i+2}\ge u-d-2\rho_0.
\]
Over $w$ consecutive such pairs this gives $v_i-v_{i+2w}\ge w(u-d-2\rho_0)>Q$, impossible.

We now cut the cycle in two places. List the block indices of the empty
classes $C_i^1$ in increasing order within the chosen pairs. The first and last
differ by at least $2\ell_0-4w+1$ and at most $2\ell_0-1$. Both distances
around the block cycle exceed $g+1$ since $M\ge2$. By Claim~2 they belong
to different intervals of consecutive empty classes, since each such interval
projects to at most $g+1$ consecutive blocks. Choose neighboring
entries $i<j$ in different such intervals. By Claim~3 fewer than $w$ complete
pairs intervene, so $j-i\le2w+1$.

We use the bound on $j-i$ only in the block order.
Cut the class cycle just after $C_i^1$ and $C_j^1$. Each arc has a nonempty
class. No crossing matching edge traverses either cut. A crossing skip edge
over the first cut starts before $C_i^1$, so its target is in blocks
$i+1,\ldots,i+g+1$. The two target lists lie in at most $g+1+j-i\le\ell_0$
consecutive blocks. Delete their distinguished targets and $F$.
Since $u+\ell_0<k$, both arcs retain nodes yet no crossing edge joins them.
\end{proof}
\Needspace{6\baselineskip}
\begin{proof}[Proof of Theorem~\ref{large}(ii)]
Take $w=\ceil{\sqrt k}$, $u=\floor{k/3}-w$ and $d=u-2w$.
Use all $M=2^u$ subsets, so $\rho_0=0$. For large $k$ we have
$d>0$, $u+\ell_0=3u+4<k$, $w(u-d)=2w^2>Q$ and $N\ge D$.
By Lemmas~\ref{connected} and~\ref{obstruction},
$\bip(G)<k$ and $\kappa(G)=D=2k+d=\tfrac73 k-O(\sqrt{k})$.
Indeed $g+u<D$ leaves a right node of degree $D$ in each unenlarged block.
Since $2DN+u=O(k^2 2^{k/3-\sqrt{k}})\le2^{k/3}$, we can enlarge one left
part to reach $n$ nodes. Thus $f(k,n)>D$, and taking $n=\ceil{2^{k/3}}$
gives $\log n=\Theta(D)$.
\end{proof}

\section{Hardness of approximation}\label{hard}
Bang-Jensen et al.~\cite[Theorem~12]{bbhy} proved hardness for minimum
degree. For fixed $k\ge2$, hardness of deciding $\bip(G)\ge k$ follows
from the reduction of Bang-Jensen and Yeo~\cite[Lemma~2.3 and proof of Theorem~3.1, pp.~4--7]{by}.
In a yes instance the crossing edges initially form $K_{2k,2k}$ minus
$k$ edges. Fewer than $k$ node deletions leave both parts larger than $k$,
so the missing edges cannot disconnect the graph. Each subsequent node
has at least $k$ earlier neighbors across the cut, preserving $k$-connectivity.
Their converse needs only minimum crossing degree at least $k$.
\begin{theorem}[Full connectivity or half]\label{gap}
For every fixed $K\ge2$, given a triangle-free graph $G$ with
$\kappa(G)=K$, it is NP-hard to distinguish $\bip(G)=K$ from
$\bip(G)=\ceil{K/2}$.
For fixed $0<\varepsilon,\rho<1$, approximating $\bip(G)$ within
$2-\varepsilon$ remains NP-hard on triangle-free graphs with $\kappa(G)\ge n^{1-\rho}$.
\end{theorem}
Given $h$ elements and $t$ triples of distinct elements, a \textbf{proper
2-coloring} gives both colors to each triple. Deciding whether one
exists is NP-complete~\cite{hyper,ddd}. Put $j=\ceil{K/2}$.

\begin{proof}
A matching of size $s$ joins two $s$-connected graphs into an
$s$-connected graph, since fewer than $s$ deletions leave both connected
and some matching edge intact.

Start with a block $P=K_{K,K}$. For each element $i$ occurring in $d_i$
triples, add a block $K_{K,z_i}$, where $z_i=2K+Kd_i+1$. Call its right
nodes \textbf{clones}. Use a fresh clone for each edge leaving the block.
Match $K$ clones to one part of $P$ and another $K$ to its other part.

For each triple take a $K_{K,K}$ with $j$ left and $K-j$ right nodes
\textbf{marked}. Join each marked node to one clone of each element of
the triple. Each element block has one unused clone (Figure~\ref{fig:triple}).
\begin{center}
\begin{tikzpicture}[x=1cm,y=.62cm,font=\small,
  v/.style={circle,draw=ink,fill=white,inner sep=2pt},m/.style={v,fill=ink}]
\foreach \i in {1,2,3}{
  \coordinate (L\i) at (0,3-\i);
  \coordinate (R\i) at (2,3-\i);
}
\foreach \i in {1,2,3}{\foreach \j in {1,2,3}{\draw[ink!65] (L\i)--(R\j);}}
\foreach \u in {L3,R2,R3}{\node[v] at (\u) {};}
\foreach \u in {L1,L2,R1}{\node[m] at (\u) {};}
\node[left] at (L1) {$u$};
\node[left] at (L2) {$v$};
\node[right] at (R1) {$w$};
\node[below=2pt] at (1,0) {Triple block};
\foreach \i/\u in {0/u,1/v,2/w}{
 \coordinate (p\i) at (4.8+2.6*\i,2);
 \node[m,label=above:$\u$] at (p\i) {};
 \foreach \j/\a in {-1/a,0/b,1/c}{
  \draw[draw=mark] (p\i)--(4.8+2.6*\i+.74*\j,0) node[v,label=below:{$\a_{\u}$}] {};
 }
}
\end{tikzpicture}\par\nopagebreak
\refstepcounter{figure}\label{fig:triple}
\begin{minipage}{.94\linewidth}\small
\textbf{Figure \thefigure.} For $K=3$ the block of $\{a,b,c\}$ has two marked
left nodes and one marked right node. Their external edges are shown separately.
The nine endpoints are distinct clones.
\end{minipage}
\end{center}
Why mark both parts? If the graph of crossing edges is $(j+1)$-connected,
all clones of each element must lie on one side, giving its color. In a
monochromatic triple, crossing paths from a fixed unmarked node can
leave only through marked nodes of one part, at most $j$ nodes.

Each block after $P$ attaches by a matching of size $K$. For a triple,
use one edge per marked node. The unused clones have degree $K$, so
$\kappa(G)=K$. The graph is triangle-free since every external edge meets
a clone, clones are independent and each has at most one external neighbor.

Given a proper 2-coloring, put the clones on the side of their color
and make every internal edge cross. Each element block attaches to $P$
by a crossing matching of size $K$. Every marked node sees both colors
outside its block. Choosing one crossing edge at each gives a matching
of size $K$ since the clones are distinct. Hence $\bip(G)=K$.

Even without a proper coloring, put all clones on one side and all left
nodes of triple blocks on the other, keeping all internal edges crossing.
The $j$ marked left nodes of each triple give a crossing matching to
earlier blocks. Thus $\bip(G)\ge j$ and the cut keeps all edges of $P$.

Conversely, suppose a cut gives a $(j+1)$-connected graph. In each
element block the unused clone has at least $j+1$ neighbors across
the cut. A clone on the opposite side would have at most
$K-(j+1)+1\le j$ crossing neighbors. Thus the clones give a color to
each element.

If a triple is monochromatic, start at an unmarked node. Each internal
crossing edge changes both the part and the side of the cut. Thus only
one part can be reached on the side opposite the common color before
leaving the block. Deleting its at most $j$ marked nodes separates the
starting node from $P$, a contradiction. Hence every triple gets both
colors, so $\bip(G)\le j$ if no proper 2-coloring exists.

There are $N=2K+(3K+1)h+5Kt$ nodes and
$K^2+(2K^2+3K)h+(4K^2+3K)t$ edges. For $h+t\ge1$
the order is $\Theta(K(h+t))$ and the size is $O(KN)$.

Fix $0<\varepsilon,\rho<1$ and take $K=2(h+t)^\tau$ with
$\tau=\ceil{1/\rho}$. The reduction is polynomial and
$N^{1-\rho}/K=O((h+t)^{1-(\tau+1)\rho})=o(1)$.
Thus $\kappa(G)=K\ge N^{1-\rho}$ for large $h+t$. A $(2-\varepsilon)$-approximation
would distinguish the cases since $K/(2-\varepsilon)>K/2=j$.
\end{proof}

\section{A randomized approximation algorithm}\label{alg}
We analyze a variant of the random-cut argument of Christoph, Hunter and
Sudakov~\cite[Lemmas~7.1 and~7.2]{chs}. After deleting a minimum node-cut,
we may choose any remaining component. For $K=\kappa(G)\ge C\log n$ we
bound the failure probability by $2^{-\Omega(K)}$.

Include each node in $X$ independently with probability $1/2$.
In $G[X,\overline X]$ delete a minimum node-cut $S$ (possibly empty)
and let $A$ be the node set of any remaining component.
Keep the cut on $A$. Place each node outside $A$ on the side giving
it more crossing edges to $A$. Break all ties by fixed rules.
Return the better of the two cuts, comparing their node connectivities.

Why does one change suffice? On a random half $Z$ of the nodes, the crossing
edges usually give at most two components, each containing many neighbors
of every node. If both cuts fail, fixing membership in $Z$ for just a few
nodes forces one of these properties to fail. We use $Z$ only in the proof.

\begin{lemma}[Components of a random cut on a random set]\label{two}
Let $K=\kappa(G)$. Choose $Z$ independently of $X$, including each node
independently with probability $1/2$. Let $J$ be the subgraph of
$G[X,\overline X]$ induced by $Z$. There are absolute constants $C,\sigma_0>0$
such that if $K\ge C\log n$, then with probability at least $1-2^{-\sigma_0 K}$,
$J$ has at most two components and every node of $G$ has at least $K/8$
neighbors in $G$ in each of them.
\end{lemma}
\begin{proof}
Use the search of~\cite[Lemma~7.2]{chs} with a fixed neighbor order. Condition on $s\in Z$ and
its side of the cut. Starting at $s$, process reached nodes in breadth-first
order. At $u$ test each unexamined neighbor $v$ once, reaching it if
$v\in Z$ and $uv$ crosses. Mark $s$ examined at the start. Never retest
a rejected node. The reached set lies in the component of $s$ in $J$.

For example, take a triangle $s,u,v$ in $Z$ with $s,v$ on one side and
$u$ on the other. From $s$ we reach $u$ and reject $v$. Although $uv$
crosses, we do not reconsider $v$ when examining the neighbors of $u$.

At its first test, neither the side of $v$ nor its membership in $Z$
has been exposed. Each test therefore succeeds with conditional probability
$1/4$. Now sample $W$ at rate $1/4$ conditioned on $s\in W$. The same
search accepting $v$ exactly when $v\in W$ finds the component of $s$
in $G[W]$. Its tests have the same conditional probabilities, so the two
reached sets have the same distribution.

Before conditioning on $s\in W$, the node sampling bound~\eqref{node-sampling}
and Chernoff bounds give, except with probability $2^{-\Omega(K)}$, that
$G[W]$ is connected, $|W|>n/5$, and every node has at least $K/8$ neighbors in
$W$. Conditioning multiplies the error by at most four. The component of $s$ in $J$
contains the reached set. Thus it too has more than $n/5$ nodes and contains
at least $K/8$ neighbors of every node of $G$. Take a union bound over
$s$ and use $|Z|<3n/5$ except with probability $2^{-\Omega(n)}$.
Three components of more than $n/5$ nodes each cannot fit. Increasing
$C$ absorbs the factor $n$ into the exponential bound.
\end{proof}
\begin{theorem}[A random cut]\label{repair}
For absolute constants $C,c_*>0$, if $K=\kappa(G)\ge C\log n$,
a random cut followed by one polynomial-time modification gives a spanning bipartite
subgraph of connectivity at least $c_*K$ with probability $1-2^{-\Omega(K)}$.
\end{theorem}
\begin{proof}[Proof of Theorem~\ref{repair}]
Choose $c_*$ small and $C$ large so $q_0=\ceil{c_*K}$ satisfies
$2q_0\le K/8$ and $2q_0+3\le\sigma_0 K/2$. Fix $X$ for which both cuts
have connectivity below $q_0$. Require that $Z$ avoid $S$, where $|S|<q_0$.

If some node outside $A$ has fewer than $2q_0$ neighbors in $A$, require
that $Z$ contain one specified node of $A$. Its component in $J$ lies in
$A$, so the outside node has fewer than $K/8$ neighbors in that component.

Otherwise $|A|\ge 2q_0$ and each outside node has at least $q_0$ crossing
neighbors in $A$ after the change. If the cut on $A$ were $q_0$-connected,
so would be the modified graph. Hence the cut on $A$ has a node-cut of
size below $q_0$. Require that $Z$ avoid it too and contain a specified
node in each of two resulting components and one outside $A\cup S$.
This forces at least three components in $J$.

Either case fixes at most $2q_0+3$ independent choices. Thus conditional
on any such $X$, the conclusion of Lemma~\ref{two} fails with probability
at least $2^{-2q_0-3}$. Averaging over $X$ and applying Lemma~\ref{two} gives
\[
 2^{-2q_0-3}\Pr[\text{both cuts fail}]\le
 \Pr[\text{the conclusion of Lemma~\ref{two} fails}]\le 2^{-\sigma_0 K}.
\]
Thus both cuts fail with probability at most $2^{2q_0+3-\sigma_0 K}\le2^{-\sigma_0 K/2}$.
\end{proof}
Since $\bip(G)\le K$, the approximation factor is at most $1/c_*$.

\section{Bipartite connectivity under a budget}\label{joint}
What is the cost of requiring the output to be bipartite?
We first find a highly connected graph within budget and then apply
Theorem~\ref{repair}. Even for unit costs, a factor below two becomes NP-hard.

\begin{corollary}\label{bbudget}
There are absolute constants $C',c_*>0$ such that for $K_B\ge C'\log n$
a randomized polynomial-time algorithm finds with high probability a
spanning bipartite subgraph of cost at most $B$ and connectivity at least
$c_*K_B/1.97$. For $K_B\gg\log n$ the bound improves to
$c_*(\gamma(1)-o(1))K_B$. Both bounds also hold with prescribed upper
degree bounds imposed on both optima.
\end{corollary}
\begin{proof}
Let $H$ be the output of Corollary~\ref{budget}. Apply Theorem~\ref{repair} to $H$
with fresh randomness to obtain a spanning bipartite subgraph $J$. For $C'$
large enough, with high probability
\[
 c(J)\le c(H)\le B,\qquad
 \kappa(J)\ge c_*\kappa(H)\ge c_*K_B/1.97\ge c_*b_B/1.97 .
\]
Deleting edges preserves upper degree bounds and costs are nonnegative.
For $K_B\gg\log n$ use $\kappa(H)\ge(\gamma(1)-o(1))K_B$ instead.
\end{proof}

For unit costs without degree bounds, apply Theorem~\ref{repair} directly
to Nutov's solution~\cite{n13}. This gives connectivity at least
$c_*(K_B-1)$ with high probability when $K_B-1\ge C\log n$.

With unit costs and $B=|E|$ the budget imposes no restriction.
The next result shows that the hardness persists even when $B/|E|\to0$.
\begin{separation}[The cost of requiring bipartiteness]\label{sep}
Fix $0<\varepsilon,\rho<1$. Approximating $b_B$ within
$2-\varepsilon$ is NP-hard even on triangle-free graphs with unit costs,
$K_B\ge b_B\ge n^{1-\rho}$ and $B/|E|=o(1)$. The instances can be
chosen so that $K_B/\kappa(G)\to1-\delta$ for a fixed $\delta>0$.
\end{separation}
Without the bipartiteness requirement, Nutov~\cite[Theorem~2(iii)]{n13}
attains connectivity at least $K_B-1$ in polynomial time on the same inputs.
\begin{proof}[Proof of Theorem~\ref{sep}]
Take rational $0<\delta<\varepsilon/2$. In Section~\ref{hard} set
$s_0=h+t$, $K=2{s_0}^{\ceil{2/\rho}}$, and $d=\floor{(1-\delta)K}$.
Call the resulting graph $G_0$, of order $N=\Theta(Ks_0)$ and size
$O(KN)$. Add a disjoint $K_{N,s_0N}$ and join its smaller side by a
matching of size $K$ to the $K$ left nodes of $P$. The graph remains
triangle-free and $K$-connected. Each unused clone still has degree $K$.
Give every edge unit cost and set
\[
                 B=|E(G_0)|+K+d((s_0+1)N-d).
\]
In the added block retain all edges incident to $d$ designated nodes
on each side. After fewer than $d$ deletions a designated node remains
on each side. Every remaining node is adjacent to one of them. Keep the old graph
and the matching. This costs $B$ and gives $K_B\ge d$.
The $s_0N$ nodes of the larger side have no other neighbors, so
\[
             d\le K_B\le B/(s_0N)=d+O(K/s_0).
\]
Thus $K_B/K\to1-\delta$, $B/|E|=O(1/s_0)$, and $n=(s_0+2)N$ gives
$n^{1-\rho}/K=O({s_0}^{-2\rho})$.

In both cases Section~\ref{hard} gives a $K/2$-connected spanning
bipartite subgraph of $G_0$ containing all edges of $P$.
In a yes instance take the $K$-connected one from Section~\ref{hard}.
The left nodes of $P$ are on the same side. Put the smaller part of
the added block opposite them. Keep the bipartite subgraph, the matching
and the designated edges. This costs at
most $B$. The two graphs joined by the matching give
$b_B\ge K/2\ge n^{1-\rho}$ in both cases and $b_B\ge d$ in a yes instance.

In a no instance, even without the budget the upper bound $K/2$ holds.
No clone acquired a neighbor and no new edge leaves a triple block. The arguments for clones and triples in
Section~\ref{hard} still apply. Thus $b_B=K/2$ in this case, whereas
$d>(2-\varepsilon)K/2$ for large $s_0$ in the yes case.
A $(2-\varepsilon)$-approximation would therefore distinguish the cases.
\end{proof}

\section{Thresholds and open questions}\label{limits}
\subsection{The exponent in Theorem~\ref{ordinary}}\label{sec:exponent}
No exponent below two suffices in place of four in Theorem~\ref{ordinary}.
The following estimate also applies to random orientations and to the
smaller counterexamples in Appendix~\ref{order}.

\begin{lemma}[A binomial point probability]\label{lowerbound}
For integers $K\ge1$ and $0\le m\le K$,
\[
 \Pr[\operatorname{Bin}(K,1/2)=m]\ge \frac{e^{-(K-2m)^2/K}}{4\sqrt K}.
\]
\end{lemma}
\begin{proof}
For $m=0,K$ use $2^{-K}\ge e^{-K}$. Otherwise let $r=m/K$ and
$X_p\sim\operatorname{Bin}(K,p)$. Comparing consecutive probabilities
shows that $m$ is a mode of $X_r$. As $\operatorname{Var}(X_r)\le K/4$,
Chebyshev's inequality gives $\Pr[|X_r-m|\le\sqrt K]\ge3/4$.
There are at most $2\sqrt K+1$ integers in this interval, so
$\Pr[X_r=m]\ge1/(4\sqrt K)$. By weighted AM--GM,
\[
 \left(\frac{\Pr[X_r=m]}{\Pr[X_{1/2}=m]}\right)^{1/K}
 =(2r)^r(2-2r)^{1-r}\le 2r^2+2(1-r)^2=1+(1-2r)^2\le e^{(1-2r)^2}.\qedhere
\]
\end{proof}

Take $K_{K,n-K}$ with $K=\ceil{\log^2 n}$, $p=1/2$ and
$\eta=1/(6\sqrt{\log n})$. The sampled degrees on the larger side are
independent $\operatorname{Bin}(K,1/2)$ variables. For $m=\floor{(1/2-\eta)K}$
we have $(K-2m)^2/K=4\eta^2K+O(1)$. By Lemma~\ref{lowerbound}, each
degree equals $m$ with probability at least $n^{-1/9+o(1)}$.
With high probability some degree is $m<(1-\eta)K/2$, although
$\eta^\lambda pK\gg\log n$ for every $\lambda<2$.

\subsection{Random orientations}
In a random orientation of $K_{K,n-K}$, $1\le K\le n/2$, the outdegrees
on the larger side are independent $\operatorname{Bin}(K,1/2)$ variables.
For $K\le\xi\log n$ with fixed $\xi$, choose $0<\delta<1/2$
with $4\delta^2\xi<1$. By Lemma~\ref{lowerbound} each outdegree equals
$\floor{(1/2-\delta)K}$ with probability at least $n^{-4\delta^2\xi+o(1)}$.
With high probability some node has this outdegree. A $(1/2-o(1))K$ guarantee thus requires $K\gg\log n$.

For $K\ge2$ these graphs still admit a $\floor{K/2}$-connected orientation.
Split each side into two almost equal parts and orient the four parts cyclically,
alternating sides. Fewer than $\floor{K/2}$ deletions leave each part nonempty.

\subsection{Fractional sampling and budgets}
Even at $p=1$, a small constant multiple of $\log n$ need not suffice
for connectivity.
Adapt the example of~\cite[Observation~5.4.2]{mg}. Join $5^K$ disjoint
cliques of order $2K+1$ in a chain by matchings of size $2K$ between
consecutive cliques. Give internal edges value one and matching edges
value $1/2$. For $\ell=|\partial\bis{A}|<K$ a clique meeting both $A$ and $A^*$ contributes at
least $K-\ell$. Otherwise two consecutive cliques lie on opposite sides
after removing the boundary and their matching contributes at least
$K-\ell$. Thus~\eqref{lp} holds. In $G_x$ each of the $5^K-1$ matchings
independently loses all its edges with probability $4^{-K}$.
Hence $G_x$ is disconnected with probability tending to one.

A factor below two for Budgeted Connected Subgraph on all inputs would
decide Hamiltonian cycle. With unit costs and budget $n$ on a connected
graph of order $n\ge3$, any $2$-connected solution is a spanning cycle.
If none exists, a spanning tree is optimal.

\subsection{Open questions}
\begin{itemize}
\item Can the exponent $4$ in Theorem~\ref{ordinary} be reduced to $2$?
Does independent node sampling at rate $q$ preserve $(1-o(1))q^2 K$
connectivity when $q^2K\gg\log n$?
\item Can we find a $k$-connected orientation deterministically in polynomial
time under the assumptions of Corollary~\ref{orientation}?
\item Is $\gamma(1)=\alpha$? Can dependent rounding at cost $cx$ retain
$(1-o(1))K$ when $K\gg\log n$? Can we reach $K/2-o(K)$ deterministically
at that cost for all $n$?
\item Does $\bip(G)$ admit a constant-factor approximation in general?
By Theorem~\ref{repair} only $\kappa(G)<C\log n$ remains. Is approximation
within some constant above two NP-hard?
\item Is $f(k,n)\le(2+o(1))k$ when $\log n=o(k)$? The examples of
Theorem~\ref{large}(ii) have $\log n=\Omega(k)$.
\end{itemize}

\appendix
\section{Smaller counterexamples}\label{order}
\subsection{A regular graph on at most \texorpdfstring{$9k+3$}{9k+3} nodes}
\begin{proposition}\label{regular}
For $k\ge4$ let $a$ be the smallest odd integer greater than $k$.
The order bound in Theorem~\ref{small} can be reduced to
$n_k=3(2k-1+a)\le9k+3$. At order $n_k$ the graph can be $(2k-1)$-regular.
\end{proposition}
\begin{proof}
Recall the construction of Theorem~\ref{small} with $D=2k-1$. Keep the external edges, shrink $R_i$ to size $a$
while retaining $x_i$, and omit $b_i x_i$.
On $L_i$ arrange the nodes cyclically, join pairs at distance
at most $(D-a)/2$, then remove a matching of consecutive pairs covering
all but $y_i$. This works since $D-a$ is even and at least two.
Every left node except $y_i$ gains $D-a-1$ neighbors on the left
and one matching neighbor outside. The node $y_i$ gains $D-a$ on
the left. The extra edge at each of $b_i,x_i$ compensates for the omitted edge.
Thus the graph is $D$-regular of order $3(D+a)=n_k$.

If $G[X,\overline X]$ has minimum degree at least $k$, the nodes of $R_i\setminus\{x_i\}$ are again on one side. A left node on that side
would lose $a-1\ge k$ neighbors, leaving fewer than $k$. Thus $L_i$ lies on the other side, forcing $x_i$ as before and giving the same node-cuts.

Delete at most $D-1$ nodes. A block retaining a node of
$R_i\setminus\{x_i\}$ stays connected unless precisely
$L_i\setminus\{b_i\}$ was deleted. Then both pieces attach to the two
intact blocks. If all blocks stay connected the disjoint edges suffice.

Suppose all of $R_i\setminus\{x_i\}$ was deleted. At most $D-a\le k-2$
deletions remain, so the other two blocks stay connected and joined.
If $x_i$ remains, it joins all remaining left nodes except possibly
$b_i$. An edge of the matching from $A_i$ remains, and $b_i$ cannot
be isolated since it has degree $D$.

If all of $R_i$ was deleted, suppose a remaining component $Z$ on the left fails to attach. Pick $v\in Z$, taking $y_i$ if present. Of its
at least $D-a$ neighbors outside $R_i$, at least $D-a-|Z|+1$ were
deleted. The other $|Z|-1$ nodes have distinct external matching
neighbors, also deleted and different from the external neighbors of
$v$. This requires $D-a$ deletions beyond $R_i$, one too many.

Add nodes as in Theorem~\ref{small}, leaving $y_1$ of degree $D$.
A left node on their side of the cut gains no crossing neighbors.
The same cut with the three left parts on sides $0,1,0$ gives the lower
bound $\bip(G)\ge k-1$. Indeed, after at most $k-2$ deletions both parts
of each block have at least two nodes left, so omitting $b_i x_i$ does
not disconnect it, and both crossing matchings retain an edge.
\end{proof}
\subsection{The tradeoff between order and connectivity}
\begin{proposition}\label{orders}
\textup{(a)} For each fixed integer $d\ge1$ and all sufficiently large $k$,
there is a $(2k+d)$-connected graph on $O_d(k^2)$ nodes with no
$k$-connected spanning bipartite subgraph.

\textup{(b)} For all sufficiently large $k$ and every $n\ge k^4$,
\[
 f(k,n)\ge 2k+\Omega\bigl(\sqrt{k\min\{k,\log n\}}\bigr).
\]
\end{proposition}
\begin{proof}
\textup{(a)} Take $u=d+4$, $w=\ceil{k/4}$ and all $M=2^u$ subsets of $F$.
Then $w(u-d)=4w\ge k>Q$ and $u+\ell_0=k/2+O_d(1)<k$ for large $k$.
Since $N\ge4\ell_0>2k+d$, Lemmas~\ref{connected} and~\ref{obstruction} apply.
The graph has $2DN+u=O_d(k^2)$ nodes.

\textup{(b)} Take $u=\floor{k/3}$ and $w=\ceil{\sqrt k}$. Round
$\varepsilon\sqrt{k\min\{k,\log n\}}$ down to an integer $t$ of the
same parity as $u$, for a small fixed $\varepsilon>0$.
Set $\rho_0=(u-t)/2$ and $d=t-2w$. Then $u+\ell_0=2u+t+4<k$ and
$w(u-d-2\rho_0)=2w^2>Q$. Also $d>0$ since $w=o(t)$.

A \textbf{Hamming ball} of radius $\rho_0$ about $Z$ consists of the sets
$Y$ with $|Y\triangle Z|\le\rho_0$. By Lemma~\ref{lowerbound} with $K=u$
and $m=\rho_0$, its fraction $\theta$ of all subsets of $F$ satisfies
\[
 \theta\ge 2^{-u}\binom{u}{\rho_0}\ge\frac{e^{-t^2/u}}{4\sqrt u}.
\]
By averaging over centers, some ball covers at least a fraction $\theta$
of the remaining subsets at each step. Thus $M=O(u/\theta)$ balls
suffice, since $2^u(1-\theta)^{2u/\theta}<1$. Repeat entries to ensure $M\ge4$,
so $N\ge D$ for large $k$. The order is $O(k^2 M)=O(k^{7/2}e^{t^2/u})$.
For small enough $\varepsilon$ this is $O(k^{7/2}n^{1/10})=o(n)$.
Enlarge one side as before and apply both lemmas.
\end{proof}

\subsection{Seven blocks at twice the target connectivity}
\begin{proof}[Proof of Theorem~\ref{large}(i)]
For $k\ge8$ take seven blocks $K_{2k,2k}$ indexed modulo seven.
Join one node $x$ to every left node. Enlarge one left side to
reach order $n$, joining added nodes to $x$ and the
entire right side. Use $Q=k-2$ targets per block and the matching rule
of Section~\ref{cycle}. Send skip edges of lengths $2,3,4$ from every block
except block $6$, which uses $2,3,5$. Each skip edge ends at the distinguished target of its destination block.
Use distinct nontargets for all matching and skip starts in a block.
A skip starts on the left for odd lengths and on the right for even lengths.

Across any partition of the blocks into two nonempty sets we can choose
$2Q+3=2k-1$ disjoint edges. If there are at least four changes around
the cycle, the boundary matchings give $4Q\ge2Q+3$ disjoint edges.
For two intervals take both boundary matchings and all three skip edges
from the last block of the shorter interval.
They end beyond the first block of the longer interval, except if the
shorter interval has length three and ends at block 6. There replace
its length-five skip edge by the length-three skip edge from the last block of
the longer interval. Add a path through $x$ using free left nodes.
As in Lemma~\ref{connected} this proves $2k$-connectivity.

Suppose $G[X,\overline X]$ is $k$-connected. We may assume $x\in X$.
As in Lemma~\ref{obstruction}, each nonempty class needs $k$
nodes incident to external crossing edges. Each block node has at most
six external neighbors, a right node at most one. Five consecutive
empty classes would separate the preceding nonempty class on deleting its $Q$ targets and $x$.

If all seven classes $C_i^1$ are nonempty, none of their edges to $x$
cross. Let $v_i$ count their targets in block $i$. The total number of target
nodes and starts of crossing matching edges in these classes is at most
$\sum_i(v_i+Q-v_{i+1})=7Q$. At each distinguished target, crossing skip edges from
these classes all have lengths of one parity. At most two such
skip edges arrive at any target, and at block $3$ at most one, since only
lengths two and three arrive there. This gives $7k\le7Q+13=7k-1$.

Choose an empty class followed by a nonempty one. Number the classes
$0,\ldots,13$ in cyclic order starting at this empty class. Let $b$ be
its original block index, so position $i$ belongs to block $b+i$ modulo
seven. Positions 1 and 8 are the two classes of one block. For $a=1,8$ consider the arc of positions $1,\ldots,a$. Both the arc
and its complement contain a nonempty class, since position 1 is nonempty
and no five consecutive classes are empty.

Let $m_a$ count the crossing matching edges with exactly one end in the
arc, and let $T_a$ consist of the distinguished targets of crossing skip
edges with exactly one end in it. No crossing matching edge traverses
the cut after position 0. The cuts after positions 1 and 8 project
to the same block transition. Each matching edge starts in just one
of the two classes of its block, so $m_1+m_8\le Q$.

We claim that $|T_1|+|T_8|\le7$. Put $\lambda_+=6$ if $b+1=6$ modulo seven
and $\lambda_+=5$ otherwise. Put $\lambda_-=4$ if $b-1=6$ modulo seven and $\lambda_-=3$
otherwise. Each target occurs in one of the following positions.
\[
\begin{array}{ll}
 T_1 & 1,3,4,\lambda_+,\\
 T_8\text{ inside the arc} & 1,2,\lambda_-,\\
 T_8\text{ outside the arc} & 9,10,11,7+\lambda_+.
\end{array}
\]
Indeed, a skip leaving position 1 ends at $3,4$ or $\lambda_+$. A skip entering
the longer arc starts strictly before position 0. The last possible start
is position $-1$, with destinations $1,2,\lambda_-$. Earlier starts can reach
at most position 3, and if $\lambda_-=4$ they reach at most position 2.
A skip leaving the longer arc starts at position 8 or earlier.
From 8 it ends at $10,11$ or $7+\lambda_+$. Starts at 7 or earlier reach at
most 12, and at most 11 when $\lambda_+=6$.

Thus the targets belong to at most five blocks, with offsets $1,2,3,4,\lambda_+$.
Each block has a single distinguished target, lying in just one class.
The only positions common to the two lists for $T_1$ and $T_8$
are $1$ and $\lambda_-$. Thus at most two targets are counted twice.
This proves the claim.

For each arc delete $x$, the targets in $T_a$ and one endpoint of
each of the $m_a$ matching edges. The sizes of the two deletion sets sum to at most
\[
  2+Q+7=k+7<2k\qquad(k\ge8).
\]
Use the smaller set. Each side contains a class of at least $k$ nodes,
so both survive, yet no crossing edge joins them.
\end{proof}

\section{Packing under one or more budgets}\label{many}
Let $r\ge1$ be an integer. A \textbf{packing} consists of $r$ spanning
subgraphs $H_i=(V,F_i)$ of $G$ with pairwise disjoint edge sets.
We want to maximize $\min_i\kappa(H_i)$ subject to $h$ budgets on
$F=\bigcup_i F_i$. Thus the incidence vector $x$ of $F$ must satisfy
$Wx\le B$, where $W$ is an $h\times |E|$ matrix and $B$ an $h$-vector,
both nonnegative and rational. We may also prescribe upper bounds on
the degrees in $(V,F)$.

If all $H_i$ are $L$-connected, averaging their incidence vectors gives
$y=x/r$ satisfying the biset LP for requirement $L$. Hence for an integer
$L\ge0$ we use the relaxation
\begin{equation}\label{packinglp}
 0\le y_e\le 1/r,\qquad
 y(\delta(\bis{A}))\ge L-|\partial\bis{A}|\quad
 \text{for every proper biset }\bis{A},\qquad x=ry,\quad Wx\le B.
\end{equation}
Impose any degree bounds on $x$. The largest feasible $L$ is an upper bound
on the optimum and can be found by the flow formulation of
Section~\ref{fractional-sec}. Requiring $x$ to satisfy the biset LP for
$rL$ would be too restrictive. All $r$ subgraphs may have the same
node-cut of size $L$. For example, identify one node of a $K_4$ with
one node of a second $K_4$. Each copy decomposes into two spanning trees.
Pairing the trees gives two edge-disjoint connected spanning subgraphs,
yet their union has a cut node.

\begin{proposition}[Packing under budgets]\label{manythm}
Let $L\gg\log n$ and $h=o(rL)$. Given a rational feasible solution
of~\eqref{packinglp}, a randomized polynomial-time algorithm finds with
high probability a packing satisfying the budgets and any prescribed degree
bounds, with $\min_i\kappa(H_i)\ge(\gamma(1)-o(1))L$.
If $\max_e y_e=o(1)$, in particular if $r\to\infty$, the bound is
at least $(\alpha-o(1))L$.
\end{proposition}
For $r=1$ and the largest feasible $L\gg\log n$, this gives more than half
the optimum under $o(L)$ arbitrary nonnegative linear budgets.

For one budget we could repeat the sampling until the budget holds.
With several budgets it may be unlikely that all hold simultaneously.
Instead we decide which edges to delete for each budget before assigning
edges to the $r$ subgraphs. This order is important. The deleted edges will
be distributed uniformly among the subgraphs, so no single subgraph is
likely to lose many edges.

\begin{lemma}[Deleting the most expensive edges]\label{prefix}
Let $x\in[0,1]^E$ and $0<\delta<1$. Select edges independently with
probabilities $(1-\delta)x_e$. For any nonnegative costs $c$ we can
reduce the total cost to at most $cx$ by deleting at most $1/\delta$
selected edges in expectation.
\end{lemma}
\begin{proof}
Number the edges by nonincreasing cost. Among the first $j$ edges, let
$N_j$ count those selected and put $X_j=\sum_{e=1}^j x_e$.
Delete the first $J=\ceil{\max_{0\le j\le |E|}(N_j-X_j)}$ selected
edges. Among the first $j$ edges at most $\max\{0,N_j-J\}\le X_j$
remain. This gives the cost bound since $c$ is a nonnegative linear
combination of the incidence vectors of these initial segments. The
coefficient for segment $j$ is $c_j-c_{j+1}$, taking $c_{|E|+1}=0$.

To bound $\Pr[J>i]$ for an integer $i\ge0$, consider
$(1-\delta)^{X_j-N_j}$. Its initial value is one. At edge $e$ the
multiplier is $(1-\delta)^{x_e}$, with an additional factor $1/(1-\delta)$
if $e$ is selected. Its conditional expectation is therefore
\[
 (1-\delta)^{x_e}\big[1-(1-\delta)x_e+x_e\big]
 =(1-\delta)^{x_e}(1+\delta x_e)\le e^{-\delta x_e}e^{\delta x_e}=1.
\]
Stop updating the value the first time $N_j-X_j>i$. Its expectation
still never increases, so the final expectation is at most one.
If $J>i$ the final value exceeds $(1-\delta)^{-i}$. Consequently
$\Pr[J>i]\le(1-\delta)^i$, and summing over $i\ge0$ gives
$\mathbb E J\le1/\delta$.
\end{proof}

\begin{proof}[Proof of Proposition~\ref{manythm}]
For $L=0$ return empty subgraphs. Otherwise $rL\le n-1$ by the
single-node cuts in~\eqref{packinglp}. We choose $\delta$ large enough
both for Lemma~\ref{round} and to make the expected number of deletions
small compared with $rL$. Write $\ell_n$ for the bit length
of $n$ and choose a power of two $\delta\in[z,2z]$ for
$z=\max\{(\ell_n/L)^{1/5},\sqrt{h/(rL)}\}$. Return empty subgraphs if
$\delta\ge1/2$. Under our hypotheses $\delta=o(1)$,
$\delta^4L\gg\log n$ and $h/\delta=o(rL)$.

Select edges as in Lemma~\ref{prefix}. Apply that lemma separately to
each budget on the same set of selected edges, breaking ties by a fixed
order. Let $D$ be the union of the resulting deletion sets.
Assign each selected edge independently and uniformly to one of the $r$
subgraphs and then remove $D$. All budgets hold since costs are nonnegative.

Write $\widetilde H_i$ for part $i$ before deletion, so $H_i=\widetilde H_i-D$.
For fixed $i$, each edge $e$ occurs independently in $\widetilde H_i$ with
probability $(1-\delta)x_e/r=(1-\delta)y_e$.
Thus $\widetilde H_i$ has distribution $G_{(1-\delta)y}$.
Apply Lemma~\ref{round} to $y$ with $p=1$ and requirement $L$.
A union bound over $r\le n$ gives the claimed connectivity for all
subgraphs before deletion with high probability.

We have $\mathbb E|D|\le h/\delta$, so $|D|\le2h/\delta$ with probability
at least $1/2$. Conditional on the selected edges, $D$ is fixed and its
edges are assigned independently and uniformly. When this size bound
holds, a Chernoff bound and a union bound show that with high probability
each subgraph loses at most $O(h/(r\delta)+\log n)=o(L)$ edges.
By Menger's theorem each edge deletion reduces connectivity by at most one.
Thus the feasibility and connectivity estimates hold simultaneously
with probability at least $1/2-o(1)$, by subtracting the probability of
a connectivity failure from the probability of the size bound.

As in Section~\ref{sec:budget}, suppose $x$ satisfies $n^{O(1)}$ additional
inequalities $cx\le B'$ with nonnegative rational data and $B'\ge rL\max_e c_e$.
We can respect all of them without counting them among the $h$ budgets.
Degree bounds qualify since $x(\delta(v))\ge rL$. Scale each nonzero
cost vector so its largest entry is one, scaling $B'$ accordingly.
The expected cost before deletion is at most $(1-\delta)B'$, so a
Chernoff bound gives violation probability at most
$e^{-\delta^2rL/3}$. Discarding trials with any violation loses only
$o(1)$ in success probability.

Each trial thus succeeds with probability at least $1/2-o(1)$.
Use the probability rounding and selection rule of Proposition~\ref{cost}
and repeat independently $O(\log n)$ times.
\end{proof}

Minimizing $\max_e y_e$ at each feasible positive $L$, rounding each
minimizer and retaining the best packing gives the coefficient
$\alpha-o(1)$ at any $L$ satisfying the hypotheses for that bound.

Suppose $x$ satisfies~\eqref{lp} for $K$ and the same budgets and degree bounds,
with $K/r\gg\log n$ and $h=o(K)$.
Then $y=x/r$ is feasible for~\eqref{packinglp} with $L=\floor{K/r}$,
since $(K-a)/r\ge L-a$ for every boundary size $a$.
Also $rL\sim K$, so $h=o(rL)$ and the preceding procedure applies.
Before deletion $\widetilde H_i$ has distribution $G_{(1-\delta)x/r}$,
so apply Lemma~\ref{round} to $x$ with $p=1/r$ and $\varepsilon=\delta$.
The same deletion and feasibility estimates give connectivity at least
$(\gamma(1/r)-o(1))K/r$ in every part, where $\gamma(1/r)\ge1-1/r$.

For bipartite subgraphs apply Theorem~\ref{repair} separately to each
member of the packing. The bipartitions may differ. Every budget holds
and a union bound gives minimum connectivity $c_*(\gamma(1)-o(1))L$,
or $c_*(\alpha-o(1))L$ if $\max_e y_e=o(1)$. At maximum feasible $L$
this gives a constant factor since $L$ bounds the bipartite optimum.

\begin{proposition}[A limit of the relaxation]\label{limit}
For integers $r,L\ge1$ and $b\ge2$ with $b$ dividing $2L$ there is a bipartite input graph
with $h=(b-1)rL$ budgets for which the largest feasible requirement
in~\eqref{packinglp} is $L$, but every feasible packing has minimum connectivity
at most $2L/b$. In particular, taking $b=5$ and $L$ a multiple of five gives $4rL$ budgets and a ratio of at most $2/5$.
\end{proposition}
\begin{proof}
Take two copies of $K_{2rL,2rL}$. Match the first left side to the
second right side. Partition these $2rL$ edges into groups of $b$.
In each group impose $x_e+x_f\le1$ for every pair $e\ne f$.
There are $(2rL/b)\binom b2=(b-1)rL$ such budgets.
Set $x_e=1/2$ on the matching and $x_e=1$ elsewhere, with $y=x/r$.
After deleting $\ell<L$ nodes, each copy is complete bipartite with at
least $2rL-\ell$ nodes on each side. Thus a cut splitting either copy has
$y$-weight at least $(2rL-\ell)/r$. A cut separating the copies has
weight at least $(2rL-\ell)/(2r)$. Both are at least $L-\ell$.
Summing the pair constraints gives total $x$-weight at most $b/2$ per
group, so the cut between the copies rules out any larger requirement.

A packing uses at most one edge per group. Hence some subgraph has
at most $2L/b$ edges between the copies, bounding its connectivity.
For $r=1$ take both copies and one edge per group. Deleting fewer than
$2L/b$ nodes leaves both copies connected and at least one edge between
them, proving equality.
\end{proof}

\aidisclosure

\pdfbookmark[1]{References}{bibliography}

\end{document}